\documentclass{article}
\usepackage{arxiv}

\usepackage[utf8]{inputenc}
\usepackage[T1]{fontenc}
\usepackage{url}
\usepackage{booktabs}
\usepackage{amsmath,amsfonts,amssymb,bm}
\usepackage{graphicx}
\usepackage{xcolor}
\usepackage{makecell}
\usepackage{arydshln}
\usepackage[caption=false,font=normalsize,labelfont=sf,textfont=sf]{subfig}
\usepackage{cite}
\usepackage{microtype}
\usepackage{hyperref}

\renewcommand{\headeright}{}
\renewcommand{\undertitle}{}

\newcommand{\hmat}{$\mathcal{H}$-matrix}
\newcommand{\hmats}{$\mathcal{H}$-matrices}

\newcommand{\add}[1]{#1}
\newcommand{\delete}[1]{\ignorespaces}
\newcommand{\replace}[2]{#2}

\title{Learning Hierarchical Matrix Operators for\\ Spatially-Varying Deconvolution}
\renewcommand{\shorttitle}{Learning Hierarchical Matrix Operators for Spatially-Varying Deconvolution}

\author{
  Nebiyou Yismaw \\
  University of California, Riverside \\
  \texttt{nyism001@ucr.edu} \\
  \And
  M. Salman Asif \\
  University of California, Riverside \\
  \texttt{sasif@ucr.edu} \\
}
\date{}

\begin{document}
\maketitle

    \begin{abstract}
    Spatially-varying imaging operators arise naturally in many computational imaging systems, including miniaturized microscopes, metalenses, and atmospheric turbulence, where the point spread function (PSF) varies across the field of view.
    Accurately modeling such operators is critical for high-quality image reconstruction, yet the full operator is prohibitively expensive to store and apply explicitly.
    Existing approaches approximate operators using a large number of masked convolutions or (nonlinear) deep networks.
    We propose learning a compressed \emph{hierarchical matrix}
    (\hmat{}) representation of the spatially-varying operator directly from paired measurement and ground-truth image data, without requiring explicit per-pixel PSF measurement or analytical operator knowledge.
    The \hmat{} partitions the operator by spatial separation between input and output regions, where numerous well-separated interactions are approximated by low-rank blocks and nearby interactions carry dense, high-rank local kernels without compromising overall model expressivity. This spatial partitioning of interactions is the core source of compression in \hmat{} representations. The learned operator is a  linear function that is solver-agnostic and can be used with classical solvers, learned denoising priors, and diffusion-based approaches without retraining.
    Our operator achieves reconstruction quality competitive with or better than end-to-end trained baselines, across a range of \replace{spatially-varying systems}{simulated spatially-varying systems and real lens captures}, while using one to two orders of magnitude fewer parameters.
    The forward pass through the operator is also substantially faster than \add{several} previously proposed application-specific alternatives.
\end{abstract}


\section{Introduction}

Imaging systems map a scene $\mathbf{x}$ to a measurement $\mathbf{y}$ through a forward operator that captures the optics, the sensor, and the medium of propagation~\cite{barrett2013foundations, bertero2021introduction}. For a wide class of systems, this map can be modeled as a linear system and takes the following integral form~\cite{kress1989linear}:
\begin{equation}
    \mathbf{y}(\mathbf{u}) \;=\; \int_{\Omega} k(\mathbf{u}, \mathbf{v})\, \mathbf{x}(\mathbf{v})\, d\mathbf{v} + \mathbf{n}(\mathbf{u}), ~~ \mathbf{u}, \mathbf{v} \in \Omega \subset \mathbb{R}^2,
    \label{eq:intro_integral_formation}
\end{equation}
where $k$ is the point spread function (PSF) that describes how a source at $\mathbf{v}$ contributes to the measurement at $\mathbf{u}$, and $\mathbf{n}$ is sensor noise. When the PSF depends only on displacement $\mathbf{u} - \mathbf{v}$, the integral reduces to a convolution with a single PSF and the operator can be applied efficiently through the fast Fourier transform. A broad class of deconvolution methods can then be applied to recover the underlying image, including classical model-based methods~\cite{krishnan2009fast, daubechies2004iterative}, end-to-end learned reconstruction networks~\cite{jin2017deep, xu2014deep}, hybrid methods that combine a forward operator with a denoiser~\cite{venkatakrishnan2013plug, romano2017little}, and more recent diffusion-based solvers~\cite{chung2025diffusion}.

In many practical settings, however, the PSF varies across the field of view because of aberrated wide-field optics~\cite{schuler2011non, sorel2008space}, miniaturized imaging systems~\cite{xie2023spatially, kohli2025ring}, lensless imaging~\cite{wu2023real, kuo2020chip}, or imaging through turbulent or scattering media~\cite{mao2021accelerating, chan2023computational}. In these systems, the PSF varies as a function of the source and output locations and the forward operator does not reduce to a convolution with a single PSF. As a result, FFT-based acceleration is no longer applicable, and explicitly storing the operator becomes expensive at practical (high) imaging resolutions. To make reconstruction practical, the dense spatially-varying operator must be approximated by a structured representation that supports efficient forward and adjoint application.

Existing approaches to model spatially-varying systems can be broadly grouped into three categories. The first uses patch-based or low-rank PSF decompositions~\cite{nagy1998restoring, hirsch2010efficient, denis2015fast, sroubek2016decomposition}\replace{; the second}{. The second} builds forward models tailored to specific imaging structure, such as rotational symmetry~\cite{kohli2025ring} or metalens PSFs~\cite{yeo2025eigencwd}\replace{; and the third}{. The third} uses end-to-end networks that map measurements directly to reconstructions~\cite{ronneberger2015u, yanny2022deep, yang2024wide}. The first class relies on \replace{fixed or calibrated bases}{a single global set of basis PSFs, which can also be learned from data~\cite{yismaw2025efficient}}. The second is tied to the assumptions of a particular imaging system, and the third can degrade under distribution shift~\cite{darestani2021measuring}.

\begin{figure*}[t]
    \centering
    \includegraphics[width=0.95\linewidth]{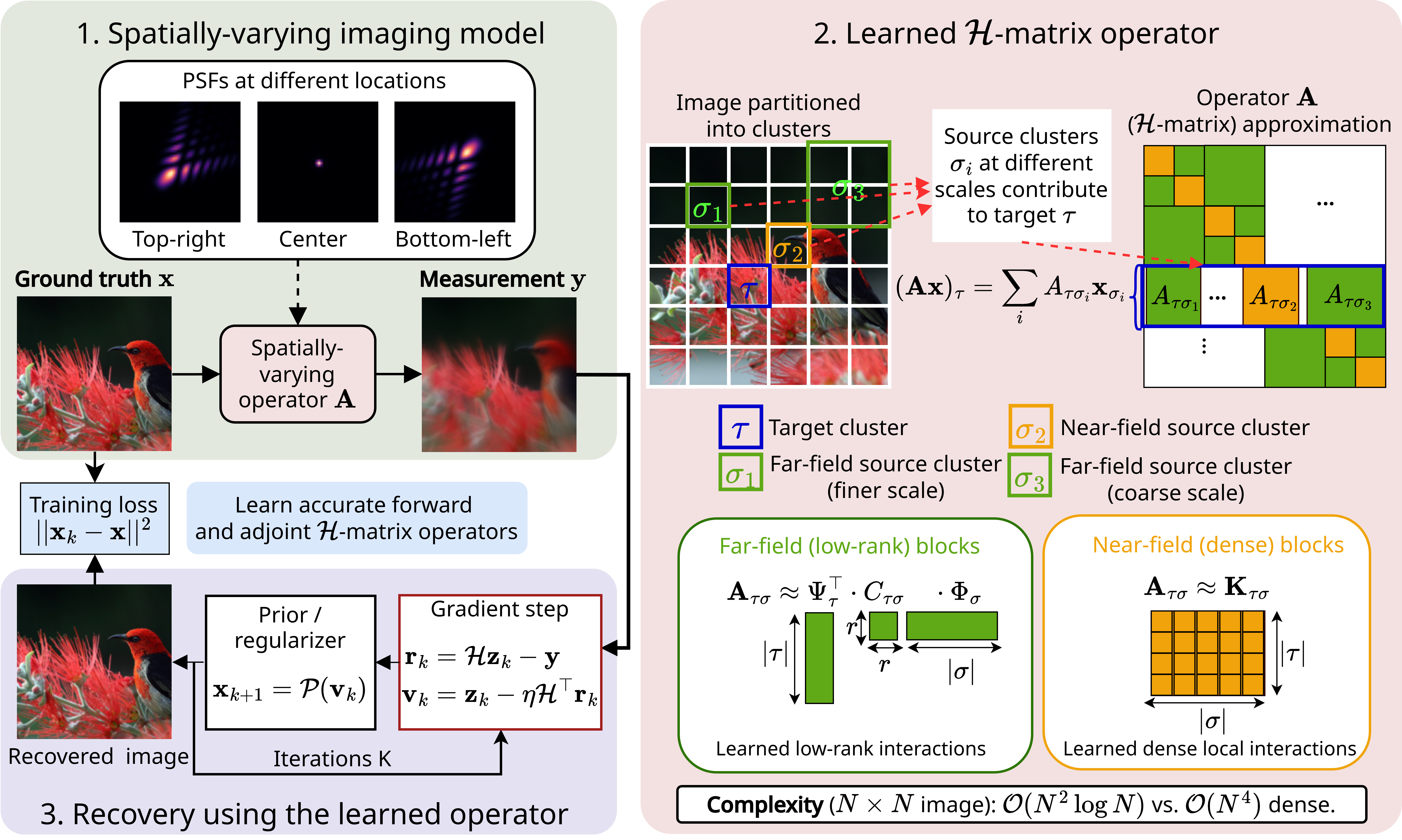}
    \caption{\textbf{Overview of the learned $\mathcal{H}$-matrix forward model.}
    \textbf{(1)} A spatially-varying imaging system with operator $\mathbf{A}$ whose
    PSF changes across the field of view. \textbf{(2)} We approximate $\mathbf{A}$
    by a learned $\mathcal{H}$-matrix that partitions the image into clusters and
    organizes their interactions by spatial scale. Well-separated clusters use
    shared low-rank factors $\mathbf{\Psi}_\tau^\top \mathbf{C}_{\tau\sigma}
    \mathbf{\Phi}_\sigma$ and neighboring clusters use dense blocks
    $\mathbf{K}_{\tau\sigma}$. This lowers the application cost from
    $\mathcal{O}(N^4)$ to $\mathcal{O}(N^2 \log N)$. \textbf{(3)} $\mathcal{H}$ is
    linear and exposes an exact adjoint $\mathcal{H}^\top$, so it trains inside an
    unrolled solver and plugs into existing solvers without retraining.}
    \label{fig:overview}
\end{figure*}

In this paper, we learn the spatially-varying operator directly, using the hierarchical-matrix ($\mathcal{H}$-matrix) format~\cite{hackbusch2015hierarchical, bebendorf2008hierarchical} as a structural prior. Rather than fixing or calibrating a small set of basis PSFs, we parameterize the blocks of an $\mathcal{H}$-matrix and learn them end-to-end from measurement and image pairs. The same architecture can be applied across diverse spatially-varying systems without system-specific symmetry or PSF assumptions, while still supporting efficient forward and adjoint application. As illustrated in Figure~\ref{fig:overview}, we approximate the spatially-varying operator $\mathbf{A}$ by a learned $\mathcal{H}$-matrix that partitions the image into clusters and organizes their interactions by spatial scale, where well-separated clusters share low-rank factors and neighboring clusters use dense blocks. The resulting operator $\mathcal{H}$ is linear and exposes an exact adjoint $\mathcal{H}^\top$, so it trains inside an unrolled iterative solver and then plugs into FISTA (Fast Iterative Shrinkage-Thresholding Algorithm), plug-and-play methods, and diffusion-based posterior samplers without solver-specific retraining.

We summarize our contributions as follows.
\begin{itemize}
      \item \textbf{Learned \hmat{} forward model.} We propose learning the components of an $\mathcal{H}$-matrix operator from data as a compact forward model for spatially-varying imaging systems. Unlike global low-rank decompositions~\cite{denis2015fast,
    sroubek2016decomposition} that approximate the operator with a single set of basis PSFs, our operator enforces a hierarchical admissibility structure that applies low-rank approximations locally at each scale, achieving $\mathcal{O}(N^2 \log N)$ complexity.
    \item \textbf{Efficient forward and adjoint operators for inverse problem solvers.} The operator $\mathcal{H}$ is linear by construction and admits an exact adjoint $\mathcal{H}^\top$, unlike end-to-end nonlinear models. This enables direct plug-in to FISTA, plug-and-play methods, and diffusion-based posterior samplers without retraining.
    \item \textbf{System-agnostic architecture.} We use the same \hmat{} architecture, without system-specific structure or symmetry assumptions, to model ring-deconvolution microscopy, metalens imaging, and spatially-varying blur combined with geometric warp\add{, as well as two real lenses learned from their calibration captures}. This demonstrates that the proposed operator can learn structurally distinct spatially-varying forward models from paired data alone.    
\end{itemize}

\section{Related Work}
\subsection{Spatially-Varying Deconvolution}

Recovering the underlying sharp image from a spatially-varying blur
requires both a representation of the forward operator $\mathbf{A}$ and a deconvolution algorithm compatible with it. When the operator is shift-invariant, it reduces to a single point spread
function that can be efficiently applied via the Fourier transform,
and deconvolution can be performed using classical methods such as
Wiener filtering. In the spatially-varying setting, no such
simplification is available, as the operator depends jointly on source and target locations. Thus, any practical method must either find a compressed and structured approximation or avoid explicit construction altogether. Prior work has approached this from several directions, including patch-based and piecewise-convolution
methods~\cite{nagy1998restoring, hirsch2010efficient}, low-rank PSF
decompositions~\cite{denis2015fast, sroubek2016decomposition},
application-specific forward models~\cite{kohli2025ring,
yeo2025eigencwd}, and more recently, end-to-end learned reconstruction networks~\cite{ronneberger2015u, yanny2022deep,
yang2024wide}.

\paragraph{PSF decompositions} An extensive summary of several matrix decomposition methods for modeling spatially-varying blur operators was presented in~\cite{denis2015fast}. One straightforward approach is to assume that PSFs are locally invariant and apply invariant convolutions followed by interpolation of the blurred images~\cite{nagy1998restoring} to smooth boundaries between regions. However, this approach lacks a physical basis and can cause boundary artifacts~\cite{denis2015fast}. The alternative ordering, in which the image is first weighted pixelwise and then convolved with a small set of basis PSFs, is the form that arises naturally from PSF interpolation~\cite{denis2015fast, gilad2006fast, hirsch2010efficient}. This order of operation was later shown in~\cite{chimitt2024scattering} to be the physically correct form for modeling how light from a source location propagates to the image plane. The convolve-then-weight form, in contrast, is the natural choice for output-indexed filtering operations such as denoising~\cite{chimitt2024scattering}. Another line of work~\cite{sroubek2016decomposition} formulates column-wise and row-wise decompositions of the discrete operator, which correspond to the weight-then-convolve and convolve-then-weight forms. A related line of work uses principal component analysis on calibrated PSFs and has been applied across domains~\cite{lauer2002deconvolution, popkin2010accurate, xiao2024large}. Recent work has explored learning a spatially-varying operator directly from paired measurements as a low-rank sum of modulated convolutions, where learned weights modulate the image before and after convolution with shared kernels~\cite{yismaw2025efficient}. However, a single global low-rank model approximates locally complex interactions poorly, a limitation our method addresses through a hierarchy of spatial scales.

\paragraph{Application-specific forward models} Several approaches design the forward operator around a structural property of a specific imaging system. Ring Deconvolution~\cite{kohli2025ring} exploits the rotational symmetry of an optical axis to reduce a spatially-varying microscopy operator to a sum of one-dimensional angular convolutions in polar coordinates. EigenCWD~\cite{yeo2025eigencwd} targets hyperbolic metalenses by sampling PSFs on a sparse grid and decomposing them with an eigen-decomposition, a direct instance of the PSF decomposition framework. MultiWienerNet~\cite{yanny2022deep} learns a reconstruction operator tied to the optics of a specific lensless miniature microscope, where the spatially-varying PSF is calibrated once and the network is trained on that fixed system. For atmospheric turbulence, the phase-to-space transform~\cite{mao2021accelerating} parameterizes the per-pixel PSF through a Zernike-coefficient field, again within the PSF decomposition framework but specialized to the turbulence statistics of a particular optical setup. These methods are designed for specific imaging systems.

\paragraph{End-to-end learned reconstruction} End-to-end methods bypass the forward operator entirely and train a neural network to map degraded measurements directly to reconstructed images. Generic restoration architectures such as U-Net~\cite{ronneberger2015u}, Restormer~\cite{zamir2022restormer}, NAFNet~\cite{chen2022simple}, and MPRNet~\cite{zamir2021multi} have been applied across a wide range of image restoration tasks without an explicit imaging model. More recent designs target spatially-varying degradations through architectural priors, including Fourier-based decoders such as FourierNets~\cite{deb2022fouriernets}, and patch- or scale-adaptive networks for non-uniform motion blur~\cite{sun2015learning,zhang2019deep}. \replace{These approaches, however, are not robust to distribution shifts.}{These approaches, however, learn the imaging system, measurement noise, and image prior jointly, and can degrade under distribution shift~\cite{antun2020instabilities, darestani2021measuring, gilton2021model}.}

\subsection{Hierarchical Matrices}

\paragraph{Classical hierarchical matrices} Hierarchical matrices (\hmats{}) were introduced in~\cite{hackbusch1999sparse, hackbusch2015hierarchical} as a sparse representation of dense kernel matrices arising from discretized integral equations. The motivation is that for a wide class of kernels, the kernel function is smooth whenever the source and target locations are well-separated. Consider such a kernel discretized on $N$ points, with the resulting $N \times N$ matrix partitioned into blocks that pair clusters of source and target points. The off-diagonal blocks pairing well-separated clusters inherit this smoothness and admit accurate low-rank approximations, while only the blocks pairing nearby clusters need to be stored densely. Applying this partitioning recursively across spatial scales produces a hierarchy of admissible far-field blocks at coarser scales and dense near-field blocks at the finest scale. This structure reduces the storage and application cost of the operator from $\mathcal{O}(N^{2})$ to $\mathcal{O}(N \log N)$ with controllable approximation error~\cite{bebendorf2008hierarchical, fenn2002fmm}.

\paragraph{Neural and learned \hmats{}} Recent work extends the \hmat{} construction to learn its bases directly from data through deep learning. A multiscale neural network approach~\cite{fan2019multiscale} parameterizes core \hmat{} operations using locally connected subnetworks. This replaces analytically derived bases with learned ones while preserving the $\mathcal{O}(N \log N)$ application cost of the underlying \hmat{} structure, with strong performance on operators arising from partial differential and integral equations. To further improve efficiency, $\mathcal{H}^{2}$-matrices~\cite{borm2010efficient} introduce nested bases across spatial scales that reduce computational complexity to $\mathcal{O}(N)$. A subsequent neural architecture~\cite{fan2019multiscale_h2} enforces these nested bases within the network, reducing the parameter count to grow linearly with the discretization size. These hierarchical principles also inspire a broader class of models, including graph neural operators with multipole-inspired hierarchical aggregation~\cite{li2020multipole}, network architectures that shape the forward pass directly as an $\mathcal{H}^{2}$-matrix-vector product~\cite{sushnikova2022fmm}, and architectures that explicitly separate near-field and far-field interactions to learn Green's operators~\cite{mcallister2025learning}.

\section{Hierarchical Matrix Operators}
\label{sec:method}

Let us assume the input scene $\mathbf{x}$ and measurements $\mathbf{y}$ in \eqref{eq:intro_integral_formation} are discretized on an $N \times N$ pixel grid. The forward model with the vectorized forms of 
$\mathbf{x,y,n}$ can be written as 
\begin{equation}
    \mathbf{y} \;=\; \mathbf{A}\mathbf{x} \;+\; \mathbf{n},
    \qquad \mathbf{x}, \mathbf{y}, \mathbf{n} \in \mathbb{R}^{N^2},
    \qquad \mathbf{A} \in \mathbb{R}^{N^2 \times N^2}.
    \label{eq:formation}
\end{equation}
The discrete operator $\mathbf{A}$ represents the kernel $k(\mathbf{u},\mathbf{v})$ of the integral model in \eqref{eq:intro_integral_formation}, where $\mathbf{v,u}$ denote the spatial locations in the input (scene) and output (sensor) images, respectively. 
In the spatially-varying case, $\mathbf{A}$ generally lacks a simple structure (e.g., circulant or Toeplitz) and can contain up to $N^4$ entries (in the worst case). Direct storage and dense application of such matrices are impractical for realistic image sizes. For $N=256$, $\mathbf{A}$ has $N^4 \approx 4.3\times10^9$ entries, about $17$~GB in single precision.

Our goal is to replace the dense operator $\mathbf{A}$ with a structured, learned hierarchical approximation $\mathcal{H} \approx \mathbf{A}$ that supports efficient forward and adjoint applications. The \hmat{} partitions the input image into spatial clusters, approximates admissible far-field interactions with low-rank blocks, and stores near-field interactions densely.
Section~\ref{sub_sec:hmat_approx} defines the cluster hierarchy and admissibility criterion.
Section~\ref{sub_sec:learned_approx} introduces the learned parameterization of the \hmat{} components, and Section~\ref{sub_sec:complexiy_analysis} provides parameter and computational complexity. Finally,
Section~\ref{subsec:training_hmat} describes the training and
integration of $\mathcal{H}$ into different reconstruction solvers.

\begin{figure*}[t]
    \centering
    \includegraphics[width=0.95\linewidth]{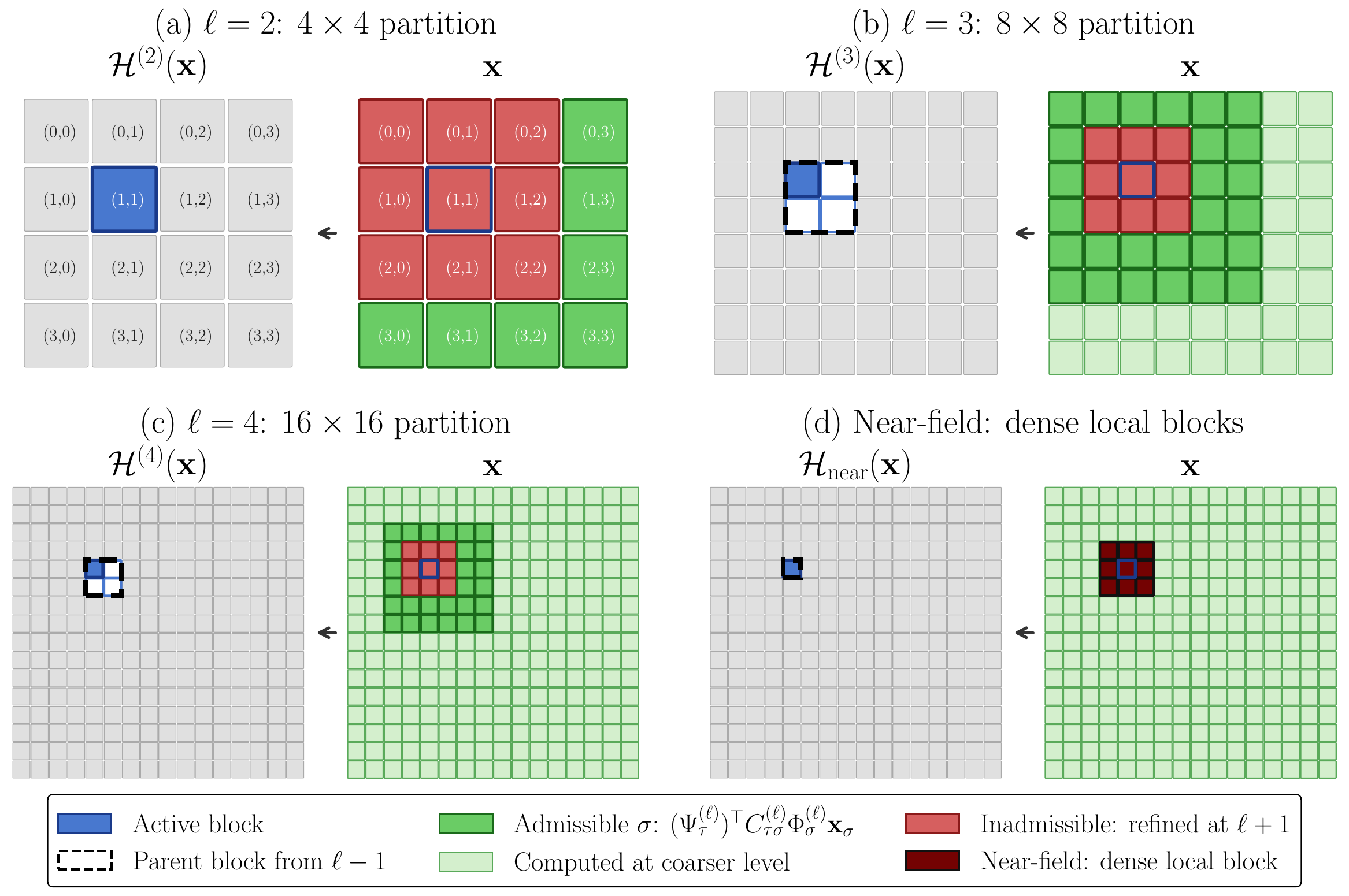}
    \caption{Hierarchical decomposition of the operator across levels. Panel (a) shows the coarsest level, where the output (left) and input (right) domains are partitioned into a $4\times4$ grid of clusters indexed $(0,0)$ to $(3,3)$. We highlight one fixed output cluster $\tau=(1,1)$ in blue and show its interactions with the source clusters $\sigma$. Admissible source clusters, far enough from the active cluster, are shown in green, and their interactions are handled by low-rank approximations, while clusters too close to be admissible are shown in red and refined into smaller clusters at the next level. \add{Dashed black outlines mark the parent block from the previous level.} Panels (b) and (c) repeat this at finer levels, approximating far-field clusters that were previously inadmissible. Panel (d) is the finest partition, where the remaining near-field interactions are kept as dense blocks rather than low-rank approximations.}
    \label{fig:h_matrix_decomp}
\end{figure*}

\subsection{Hierarchical Matrix Approximation}
\label{sub_sec:hmat_approx}

An $\mathcal{H}$-matrix exploits the fact that many dense integral operators are only locally complex.
Interactions between nearby regions may be full-rank, but interactions between well-separated source and output regions are often numerically low-rank. This
structure is valid when the kernel is sufficiently smooth away from the diagonal
and its derivatives are controlled with respect to source--output separation, formally the asymptotic smoothness condition~\cite{hackbusch2015hierarchical}.
Under these conditions, Taylor expansion or interpolation provides separable
approximations of admissible blocks, while inadmissible near-field blocks are
kept dense~\cite{hackbusch2015hierarchical,bebendorf2008hierarchical,fenn2002fmm}.
The result is a sparse hierarchical representation of a dense operator with $\mathcal{O}(N^2 \log N)$ storage and application cost for an $N \times N$ image.

Spatially-varying blur satisfies these assumptions for a broad class of physical point spread functions. 
Physical PSFs typically decay away from their center and vary smoothly across the field of view. Formally, such kernels are smooth only up to a finite order, with derivatives in either argument bounded by a nonincreasing function of the source--output
distance~\cite{escande2015sparse}. Distant source and output interactions are
therefore smooth and compressible, while the least separable interactions remain
localized near the diagonal. Motivated by this structure, we approximate $\mathbf{A}$ with a learned hierarchical matrix $\mathcal{H}$ that partitions it at multiple spatial scales,
representing far-field blocks in low-rank form and the finest-scale near-field blocks densely. Figure~\ref{fig:h_matrix_decomp} illustrates this decomposition
for a single output cluster across levels.

\noindent \textbf{Cluster partitioning.} We build a hierarchy of clusterings indexed by level $\ell \in \{2, \ldots, L\}$. At level $\ell$, the input image domain is partitioned into a uniform grid of $2^\ell \times 2^\ell$ non-overlapping spatial clusters, each covering a $p_\ell \times p_\ell$ patch of pixels with $p_\ell = N / 2^\ell$, as shown in Figure~\ref{fig:h_matrix_decomp}(a). 
We write $\tau^{(\ell)}$ for output and $\sigma^{(\ell)}$ for source
clusters at level $\ell$, and drop the superscript to $\tau, \sigma$ when the
level is clear from context. We represent the restriction of $\mathbf{x}$ to cluster $\sigma$ as $\mathbf{x}_\sigma \in \mathbb{R}^{p_\ell^2}$. With this partition, the matrix-vector product $\mathbf{A}\mathbf{x}$ can be written in block form,
\begin{equation}
    [\mathbf{A}\mathbf{x}]_\tau \;=\;
    \sum_{\sigma} \mathbf{A}_{\tau\sigma}\, \mathbf{x}_\sigma,
    \qquad
    \mathbf{A}_{\tau\sigma} \in \mathbb{R}^{p_\ell^2 \times p_\ell^2},
    \label{eq:block_product}
\end{equation}
where $\mathbf{A}_{\tau\sigma}$ denotes the sub-block of $\mathbf{A}$ coupling the source cluster $\sigma$ to the output cluster $\tau$.

\noindent \textbf{Admissibility.} To formalize the separation between far-field and near-field interactions, we introduce the notion of admissibility. A cluster pair $(\tau, \sigma)$ is admissible when their separation satisfies the standard $\mathcal{H}$-matrix criterion
$
    \eta \, d(\tau, \sigma) \;\geq\; R_\tau + R_\sigma,
$
where $d(\tau, \sigma)$ denotes the distance between the spatial supports of the two clusters, $R_\tau$ and $R_\sigma$ denote their radii, and $\eta > 0$ controls the separation threshold, which we fix to $\eta = 1$. Admissible blocks correspond to interactions between well-separated regions and are approximated in low-rank form, whereas inadmissible blocks are either refined at finer levels or, at the finest level $L$, retained as dense local blocks. For a detailed discussion on \hmat{} concepts, we refer the reader to~\cite{hackbusch2015hierarchical, bebendorf2008hierarchical, fenn2002fmm}.

\paragraph{Low-rank far-field blocks}
For an admissible pair $(\tau, \sigma)$ first resolved at level $\ell$, we approximate the block $\mathbf{A}_{\tau\sigma}$ by a rank-$r_\ell$
factorization
\begin{equation}
    \mathbf{A}_{\tau\sigma}\,\mathbf{x}_\sigma \;\approx\; 
    \big(\mathbf{\Psi}_\tau^{(\ell)}\big)^{\top}
    \mathbf{C}_{\tau\sigma}^{(\ell)}\,
    \mathbf{\Phi}_\sigma^{(\ell)}\,\mathbf{x}_\sigma,
    \label{eq:lowrank_block}
\end{equation}
with $\mathbf{\Phi}_\sigma^{(\ell)} \in \mathbb{R}^{r_\ell \times p_\ell^2}$ depending only on the source cluster, $\mathbf{\Psi}_\tau^{(\ell)} \in \mathbb{R}^{r_\ell \times p_\ell^2}$ only on the output cluster, and $\mathbf{C}_{\tau\sigma}^{(\ell)} \in \mathbb{R}^{r_\ell \times r_\ell}$ carrying the pair-specific
interaction.

\paragraph{Dense near-field blocks} Pairs $(\tau, \sigma)$ that remain
inadmissible after the finest level couple nearby clusters and are not
approximated in low-rank form. We retain them as dense blocks
$\mathbf{K}_{\tau\sigma} \in \mathbb{R}^{p_L^2 \times p_L^2}$, giving
\begin{equation}
    \mathbf{A}_{\tau\sigma}\,\mathbf{x}_\sigma \;\approx\; \mathbf{K}_{\tau\sigma}\,\mathbf{x}_\sigma.
    \label{eq:near_field_op}
\end{equation}
At the finest level, each $\mathbf{K}_{\tau\sigma}$ is small and each output cluster receives contributions from only a constant number of neighboring source clusters.

Summing the per-pair contributions of
\eqref{eq:lowrank_block} over all sources admissible at level $\ell$ defines
the level-$\ell$ far-field operator $\mathcal{H}^{(\ell)}$, and summing the
contributions of \eqref{eq:near_field_op} over the neighboring source clusters defines the near-field operator $\mathcal{H}_{\mathrm{near}}$. The full hierarchical operator combines all scales,
\begin{equation}
    \mathcal{H}\mathbf{x} \;=\; \sum_{\ell=2}^{L} \mathcal{H}^{(\ell)}\mathbf{x}
    + \mathcal{H}_{\mathrm{near}}\mathbf{x} \approx \mathbf{A}\mathbf{x}.
    \label{eq:hmatrix_decomp}
\end{equation}

\subsection{Learned Parameterization}
\label{sub_sec:learned_approx}

A straightforward parameterization of \eqref{eq:lowrank_block} and \eqref{eq:near_field_op} would learn each factor $\mathbf{\Phi}_\sigma^{(\ell)}$, $\mathbf{\Psi}_\tau^{(\ell)}$, $\mathbf{C}_{\tau\sigma}^{(\ell)}$, and $\mathbf{K}_{\tau\sigma}$ independently. This quickly becomes expensive and is inconsistent with the structure of physical imaging operators, which typically vary smoothly across the field of view.
Nearby clusters therefore tend to share similar projection, coupling, and local interaction patterns, rather than requiring independent parameters for every cluster or cluster pair. We exploit this structure by representing the factors as spatially smooth coefficient fields over compact shared dictionaries.

\paragraph{Far-field projection factors}
At each level $\ell$, we maintain shared dictionaries
$\{\mathbf{B}^{\Phi,(\ell)}_m\}_{m=1}^{M_\ell}$ and
$\{\mathbf{B}^{\Psi,(\ell)}_m\}_{m=1}^{M_\ell}$ of basis matrices, each in
$\mathbb{R}^{r_\ell \times p_\ell^2}$, together with coefficient fields
$w^{\Phi,(\ell)}_m, w^{\Psi,(\ell)}_m : \Omega \to \mathbb{R}$ stored on a
coarse $S \times S$ grid. The per-cluster factors are
\begin{equation}
\begin{aligned}
    \mathbf{\Phi}_\sigma^{(\ell)} &= \sum_{m=1}^{M_\ell}
    w^{\Phi,(\ell)}_m(c_\sigma)\, \mathbf{B}^{\Phi,(\ell)}_m, \\
    \mathbf{\Psi}_\tau^{(\ell)} &= \sum_{m=1}^{M_\ell}
    w^{\Psi,(\ell)}_m(c_\tau)\, \mathbf{B}^{\Psi,(\ell)}_m.
\end{aligned}
\label{eq:phi_psi_param}
\end{equation}
Here, $c_\tau$ and $c_\sigma$ are the cluster centers and the coefficient fields are bilinearly interpolated from the coarse grid. Thus, each factor is a smooth mixture of $M_\ell$ shared basis matrices, with mixing weights that vary smoothly across the image.

\paragraph{Far-field coupling}
With $\mathbf{\Phi}_\sigma^{(\ell)}$ and $\mathbf{\Psi}_\tau^{(\ell)}$ already
capturing the per-cluster structure, the coupling $\mathbf{C}_{\tau\sigma}^{(\ell)}$
only encodes the interaction between them, which for far-field pairs depends
mainly on the offset $\delta = \sigma - \tau$. We index it by
displacement and location instead of learning a matrix per pair. For each admissible displacement at level $\ell$, we maintain a field
$\mathbf{G}^{(\ell)}_\delta : \Omega \to \mathbb{R}^{r_\ell \times r_\ell}$ on
the same $S \times S$ coarse grid, and set
\begin{equation}
    \mathbf{C}_{\tau\sigma}^{(\ell)} = \mathbf{G}^{(\ell)}_{\sigma - \tau}(c_\tau).
    \label{eq:coupling_param}
\end{equation}
Evaluating $\mathbf{G}^{(\ell)}_\delta$ at $c_\tau$ lets the coupling vary
smoothly across the field of view.

\paragraph{Near-field blocks}
The near-field blocks $\mathbf{K}_{\tau\sigma} \in \mathbb{R}^{p_L^2 \times
p_L^2}$ are kept full-rank, and we reuse the displacement-and-location
parameterization of the coupling with dense bases.
We maintain a shared dictionary $\{\mathbf{B}^{K}_m\}_{m=1}^{M_{\mathrm{near}}}$
of dense $p_L^2 \times p_L^2$ basis blocks and displacement-indexed coefficient
fields $w^{K}_{m,\delta} : \Omega \to \mathbb{R}$ on a coarse grid, with
\begin{equation}
    \mathbf{K}_{\tau\sigma} = \sum_{m=1}^{M_{\mathrm{near}}}
    w^{K}_{m,\,\sigma-\tau}(c_\tau)\, \mathbf{B}^{K}_m.
    \label{eq:near_param}
\end{equation}
Each near-field block is a location- and displacement-dependent mixture of shared full-rank dense bases.

\subsection{Parameter and Computational Costs}
\label{sub_sec:complexiy_analysis}

We summarize the cost of applying $\mathcal{H}$ and the number of learned parameters below (full derivations are in Section~\ref{sec:supp_complexity} of the supplementary material). Let
$r_{\max} = \max_\ell \{ r_\ell \}$ denote the maximum far-field rank across
levels, $M_{\max}$ the largest far-field dictionary size, $S$ the
coarse-grid resolution of the coefficient fields, and $p_L$ the side
length of the finest cluster.

\paragraph{Computational cost} At level $\ell$, the image is partitioned
into $4^\ell$ clusters of size $p_\ell \times p_\ell$ with
$p_\ell = N/2^\ell$. Projecting every source cluster with
$\mathbf{\Phi}^{(\ell)}$ and lifting with $\mathbf{\Psi}^{(\ell)}$ costs
$\mathcal{O}(r_\ell N^2)$ per level, and the admissibility criterion
limits each output cluster to a bounded number of low-rank couplings
$\mathbf{C}_{\tau\sigma}^{(\ell)} \in \mathbb{R}^{r_\ell \times r_\ell}$,
which add $\mathcal{O}(N^2)$. The near-field blocks act on the finest clusters and contribute $\mathcal{O}(N^2)$ when $p_L$ is held constant as $N$ varies. Combining the far-field and near-field costs gives a total cost of $\mathcal{O}(r_{\max} N^2 \log N)$, compared with $\mathcal{O}(N^4)$ for a dense application of $\mathbf{A}$.
The adjoint $\mathcal{H}^\top$ inherits the same structure and
complexity.

\paragraph{Number of parameters} The far-field dictionaries
$\mathbf{\Phi}$ and $\mathbf{\Psi}$ contribute
$\mathcal{O}(M_{\max} r_{\max} N^2)$ parameters and are dominated by the
coarsest level, where the cluster size is largest. The coupling and
mixing coefficient fields live on a fixed $S \times S$ coarse grid, and
the near-field dictionary acts on the fixed-size finest clusters, so
both are independent of $N$.

\subsection{Training and Solver Integration}
\label{subsec:training_hmat}

We train the operator using paired ground-truth images and noiseless measurements. During training, $\mathcal{H}$ is used as the forward model inside an unrolled FISTA solver~\cite{beck2009fast}. 
Starting from $\mathbf{x}_0=\mathcal{H}^{\top}\mathbf{y}$, the unrolled iterations are
\begin{align}
\mathbf{z}_{k} &= \mathbf{x}_{k} + \beta_k(\mathbf{x}_{k} - \mathbf{x}_{k-1}), \\ \mathbf{x}_{k+1} &= \mathrm{prox}_{\lambda \mathcal{R}}\!\Big( \mathbf{z}_{k} - \gamma\, \mathcal{H}^{\top}\!\big(\mathcal{H}(\mathbf{z}_{k}) - \mathbf{y}\big) \Big). \label{eq:fista_iter}
\end{align}
Here, $\beta_k$ denotes the momentum parameter of FISTA in iteration $k$, $\gamma$ denotes the step size of the gradient, and \(\mathcal{R}\) denotes a regularizer with parameter \(\lambda\). We use a simple Tikhonov regularizer~\cite{tikhonov1963solution} during operator training.
The parameters of $\mathcal{H}$ are optimized through these $T$ unrolled iterations by minimizing a supervised reconstruction loss
$\mathcal{L}(\mathbf{x}_T,\mathbf{x})$. Since both $\mathcal{H}$ and its adjoint $\mathcal{H}^{\top}$ are explicit hierarchical operators, the full training pipeline is differentiable.

After training, we freeze $\mathcal{H}$ and reuse it as the forward model at test time. In the noiseless setting, we use the same FISTA solver with Tikhonov regularization~\cite{tikhonov1963solution}. For noisy measurements, the operator $\mathcal{H}$ is not retrained; instead, we change only the reconstruction algorithm and the regularization prior $\mathcal{R}(\cdot)$. Specifically, we combine the frozen $\mathcal{H}$ operator with learned denoiser priors using Plug-and-Play Half-Quadratic Splitting (PnP-HQS)~\cite{geman1995nonlinear} and with a diffusion generative prior using DiffPIR~\cite{zhu2023denoising}.

\section{Experiments}

We evaluate our learned $\mathcal{H}$-matrix operator across three \add{simulated} imaging 
tasks that span a range of spatially-varying operators. The operators include ring-deconvolution microscopy~\cite{kohli2025ring} (Sec.~\ref{sec:exp_ring}), 
metalens aberration correction~\cite{yeo2025eigencwd} (Sec.~\ref{sec:exp_metalens}), 
and Zernike polynomial parameterized spatially-varying blur and tilt operator adapted from~\cite{mao2021accelerating} (Sec.~\ref{sec:exp_turb}). \add{We further evaluate on real data captured with two physical lenses (Sec.~\ref{sec:exp_reallens}).}
These tasks demonstrate that one architecture can model distinct spatially-varying imaging systems. Additional results are provided in the supplementary material.

\paragraph{Implementation details and baselines}
The $\mathcal{H}$-matrix operator is trained end-to-end through an unrolled FISTA~\cite{beck2009fast} reconstruction, minimizing a combination of pixel-wise MSE\add{, SSIM~\cite{wang2004image},} and LPIPS~\cite{zhang2018unreasonable} perceptual losses. Optimization uses Adam~\cite{kingma2014adam} with an initial learning rate in the range $5 \times 10^{-4}$ to $8 \times 10^{-4}$. \replace{For ring deconvolution and metalens aberration correction, training and evaluation use 256 and 100 DIV2K images at 256x256 resolution. For spatially-varying blur with tilt, we use 256 training and 100 validation images from Places365 at 512x512.}{For ring deconvolution, we use $512$ training and $100$ test images from DIV2K~\cite{agustsson2017ntire} at $256{\times}256$. For metalens aberration correction, the learned operators are trained on $256$ DIV2K images and the end-to-end networks on $512$, and all methods are tested on $100$ images at $256{\times}256$. For spatially-varying blur with tilt, we use $256$ training and $128$ test images from Places365~\cite{zhou2017places} at $512{\times}512$.} FISTA is unrolled for $25$ to \replace{50}{$60$} steps during training and \replace{100 at evaluation, with step size $\gamma$ between 0.1 and 0.4 and}{runs $70$ iterations at evaluation in the noiseless setting and $100$ in the noisy settings, with} initialization $\mathbf{x}_0 = \mathcal{H}^\top \mathbf{y}$. A single operator is trained per forward model and reused across three different solvers and multiple noise levels. We use three solvers: FISTA~\cite{beck2009fast} with Tikhonov regularization~\cite{tikhonov1963solution}, Plug-and-Play HQS~\cite{geman1995nonlinear} with a pre-trained DRUNet denoiser~\cite{zhang2021plug}, and DiffPIR~\cite{zhu2023denoising} with a diffusion generative prior~\cite{dhariwal2021diffusion}. Per-task solver settings are given in Section~\ref{sec:supp_impl} of the supplementary material.

We compare against three frameworks: \textbf{model-based}, \textbf{end-to-end}, and \textbf{hybrid}. Model-based baselines include Wiener deconvolution (shift-invariant), blind deconvolution, EigenCWD~\cite{yeo2025eigencwd}, and Ring Deconvolution~\cite{kohli2025ring}. End-to-end baselines include DeepRD~\cite{kohli2025ring}, U-Net~\cite{ronneberger2015u}, \replace{and Restormer}{Restormer}~\cite{zamir2022restormer}\add{, NAFNet~\cite{chen2022simple}, and FourierNet~\cite{deb2022fouriernets}}, which map measurements directly to reconstructions. We refer to our method as \textbf{hybrid}, combining a learned forward operator with an iterative solver. \add{As a hybrid baseline, we include the learned modulated convolution operator of~\cite{yismaw2025efficient} (ModConv), trained in the same pipeline with a matched number of parameters.} Unlike the end-to-end baselines, which are retrained per setup \emph{and} noise level, ours is trained once per forward model. \replace{All baselines use public implementations and are trained on a single NVIDIA RTX 6000 Ada GPU.}{All baselines use their original implementations, and all reported times are measured on a single NVIDIA RTX 6000 Ada GPU.}

\subsection{Ring deconvolution}
\label{sec:exp_ring}

Ring convolution~\cite{kohli2025ring} models rotationally symmetric optical systems by using the fact that PSFs at the same radial distance from the optical axis are identical up to rotation. Under this assumption, the spatially-varying image formation operator is written in polar coordinates as a sum of 1D angular convolutions, one for each radial ring. For an $N \times N$ image, this gives approximately $\mathcal{O}(N)$ radial rings, each implemented using FFT-based angular convolutions, resulting in overall complexity $\mathcal{O}(N^3 \log N)$ compared to the $\mathcal{O}(N^4)$ cost of naive spatially-varying convolution. The PSFs are parameterized using Seidel coefficients estimated from a calibration image. For benchmarking, we follow the simulation pipeline of~\cite{kohli2025ring}: a fixed set of Seidel coefficients defines the radial PSF stack, which is then applied to DIV2K images using ring convolution to generate simulated measurements. We evaluate both noiseless and noisy settings.

\paragraph{Noiseless setting}
\replace{Figure 3 summarizes the performance-cost trade-off in the noiseless setting, with marker size proportional to runtime. Wiener deconvolution performs poorly because its shift-invariant PSF assumption ignores the spatially-varying blur. Blind deconvolution is the weakest baseline, as jointly estimating the PSF and image without spatial structure is severely ill-posed. Ring Deconvolution achieves strong reconstruction by solving the full locally rotationally invariant (LRI) inverse problem with the calibrated PSF stack, but at significant computational cost (26.4 s per image, 67.24M parameters). DeepRD trades accuracy for speed by replacing the iterative solver with a Seidel-conditioned network, but underfits the spatially-varying structure. Our H-matrix with FISTA achieves the highest PSNR and lowest LPIPS while using 150x fewer parameters and running 24x faster than Ring Deconvolution.}{In the absence of noise, our $\mathcal{H}$-matrix with FISTA achieves the highest PSNR. The closest baseline is Ring Deconvolution~\cite{kohli2025ring}, which solves the full locally rotationally invariant inverse problem with the calibrated PSF stack. Ours uses about $150\times$ fewer parameters and runs about two orders of magnitude faster. Full results are in Table~\ref{tab:ring_noiseless} of the supplementary material.}

\begin{figure}[t]
    \centering
    \includegraphics[width=0.6\linewidth]{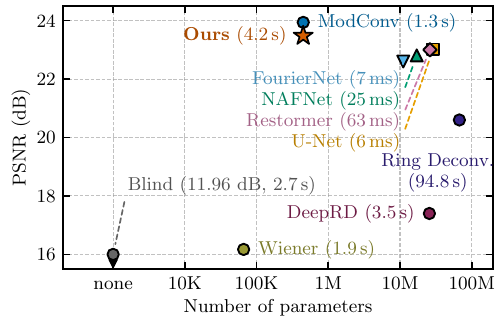}
   \caption{Performance-cost trade-off on ring deconvolution ($\sigma_n{=}0.05$). Runtime per image is in parentheses. Ours: \hmat{} + PnP-HQS. Ours beats all end-to-end
    networks with 25--65$\times$ fewer parameters, and uses $\sim$150$\times$
    fewer parameters and runs $\sim$22$\times$ faster than Ring Deconvolution.}
    \label{fig:ring_deconv_tradeoff}
\end{figure}

\begin{figure*}[ht]
    \centering
    \includegraphics[width=\linewidth]{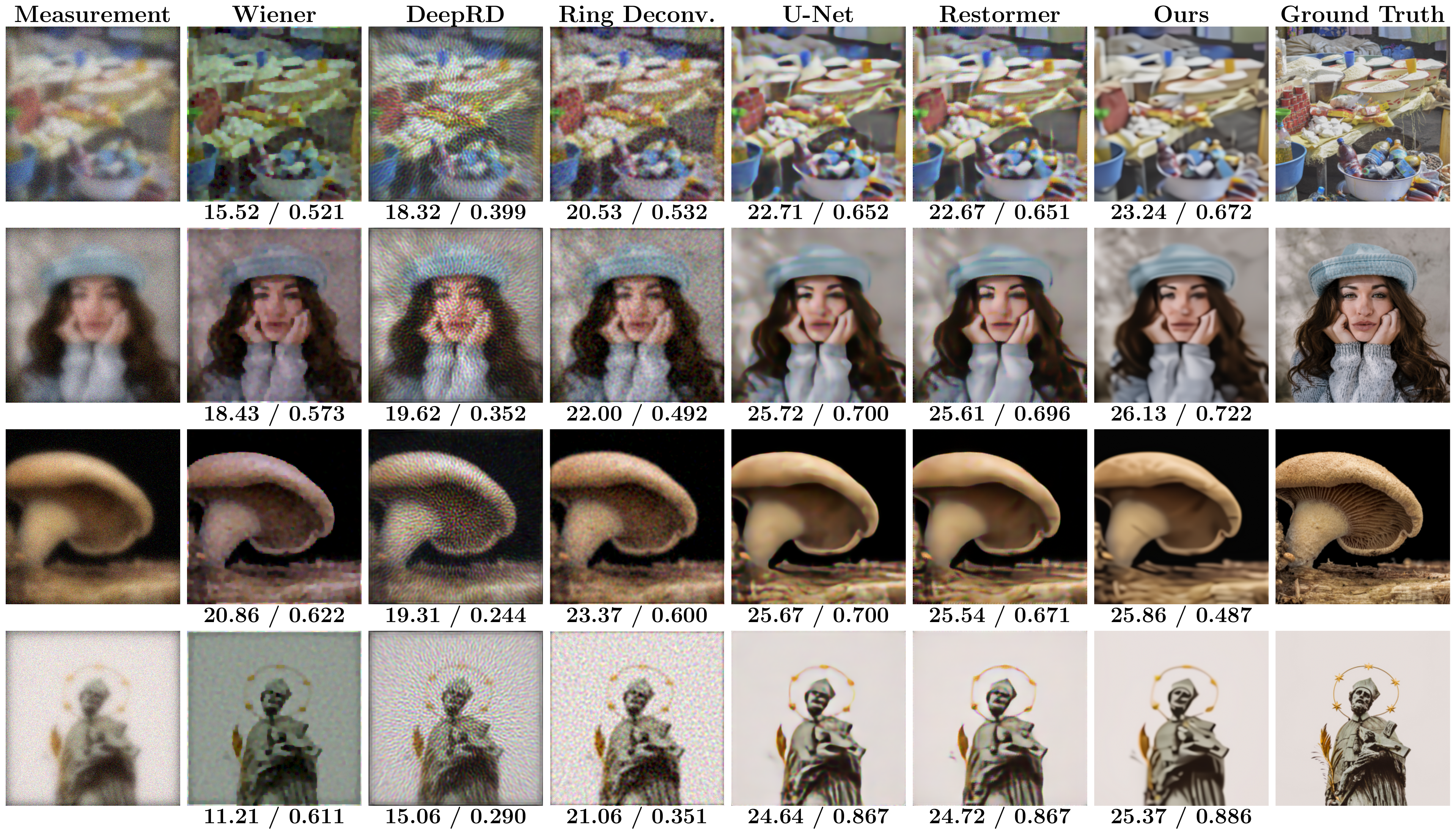}
    \caption{Qualitative comparison on ring deconvolution (PSNR/SSIM). Our method ($\mathcal{H}$-matrix + PnP-HQS) \replace{achieves the best results}{achieves higher average PSNR and SSIM than the end-to-end networks} while using significantly fewer parameters.}

    \label{fig:exps_ring_deconv_005}
\end{figure*}

\paragraph{Noisy setting}
For noisy measurements, we keep the forward operator learned in the noiseless setting fixed and replace the prior with a learned denoiser. Ring Deconvolution and DeepRD provide only limited mechanisms for handling noise. Ring Deconvolution relies on total-variation and $\ell_2$ regularization inside its iterative solver, while DeepRD applies a quantile-thresholding step. At $\sigma_n=0.05$ (Table~\ref{tab:ring_deconv_noisy}, Figure~\ref{fig:exps_ring_deconv_005}) both degrade sharply, and the shift-invariant Wiener and blind
deconvolution baselines also perform poorly. The end-to-end \replace{U-Net and Restormer}{networks} remain competitive at roughly $23$\,dB PSNR through their learned denoising capacity. Our $\mathcal{H}$-matrix with PnP-HQS \replace{achieves the best PSNR and SSIM}{outperforms all end-to-end networks in PSNR and SSIM} while using about $60\times$ fewer parameters than U-Net and Restormer and without retraining the operator for the noise level. \add{ModConv~\cite{yismaw2025efficient} with the same solver scores higher on both metrics at $\sigma_n=0.05$, while ours achieves higher PSNR at $\sigma_n=0.01$ and in the noiseless setting (Tables~\ref{tab:ring_noiseless} and~\ref{tab:ring_deconv_noisy_001} of the supplementary material).} The diffusion-prior variant trails PnP-HQS on PSNR and SSIM but improves LPIPS over PnP-HQS, consistent with score-based priors favoring perceptual quality over pixel-level fidelity. \add{Figure~\ref{fig:ring_deconv_tradeoff} relates these results to model size and runtime. Our method runs about $22\times$ faster than Ring Deconvolution, while the end-to-end networks are faster per image but are trained separately for each noise level.}

\begin{table*}[ht]
\centering
\caption{Quantitative results on ring deconvolution with measurement noise ($\sigma_n = 0.05$). \add{Time is seconds per image on one NVIDIA RTX 6000 Ada GPU. The $\pm$ values give the standard deviation across test images.} (\textbf{Bold}: best, \underline{underline}: second-best.)}
\resizebox{0.9\textwidth}{!}{%
\begin{tabular}{llccccc}
\toprule
Method & Framework & PSNR (dB) $\uparrow$ & SSIM $\uparrow$ & LPIPS $\downarrow$ & \add{Time (s) $\downarrow$} & \#Trainable Params \\
\midrule
Wiener deconvolution (invariant)        & Model-based & 16.17 $\pm$ 3.39 & 0.498 $\pm$ 0.093 & 0.538 $\pm$ 0.104 & \add{1.89} & 0.066M \\
Blind deconvolution                     & Model-based & 11.96 $\pm$ 0.47 & 0.066 $\pm$ 0.019 & 1.342 $\pm$ 0.072 & \add{2.72} & --     \\
Ring Deconvolution~\cite{kohli2025ring} & Model-based & 20.60 $\pm$ 1.53 & 0.472 $\pm$ 0.060 & 0.684 $\pm$ 0.111 & \add{94.8} & 67.24M \\
\midrule
DeepRD~\cite{kohli2025ring}             & End-to-end  & 17.40 $\pm$ 1.75 & 0.334 $\pm$ 0.044 & 0.778 $\pm$ 0.092 & \add{3.50}  & 25.67M \\
U-Net~\cite{ronneberger2015u}           & End-to-end  & 23.02 $\pm$ 2.32 & 0.642 $\pm$ 0.115 & 0.471 $\pm$ 0.145 & \add{0.006} & 28.95M \\
Restormer~\cite{zamir2022restormer}     & End-to-end  & 23.00 $\pm$ 2.31 & 0.639 $\pm$ 0.116 & \textbf{0.364 $\pm$ 0.113} & \add{0.063} & 26.12M \\
\add{NAFNet~\cite{chen2022simple}}         & \add{End-to-end} & \add{22.81 $\pm$ 2.31} & \add{0.630 $\pm$ 0.119} & \add{\underline{0.394 $\pm$ 0.115}} & \add{0.025} & \add{17.11M} \\
\add{FourierNet~\cite{deb2022fouriernets}} & \add{End-to-end} & \add{22.60 $\pm$ 2.11} & \add{0.627 $\pm$ 0.114} & \add{0.444 $\pm$ 0.125} & \add{0.007} & \add{11.10M} \\
\midrule
\add{ModConv~\cite{yismaw2025efficient} + PnP-HQS} & \add{Hybrid} & \add{\textbf{23.94 $\pm$ 2.36}} & \add{\textbf{0.672 $\pm$ 0.109}} & \add{0.424 $\pm$ 0.119} & \add{1.33} & \add{0.45M} \\
\hdashline
Ours ($\mathcal{H}$-matrix + FISTA)           & Hybrid & 21.28 $\pm$ 2.12 & 0.458 $\pm$ 0.078 & 0.642 $\pm$ 0.092 & \add{0.74} & 0.45M \\
Ours ($\mathcal{H}$-matrix + PnP-HQS)         & Hybrid & \underline{23.48 $\pm$ 2.31} & \underline{0.645 $\pm$ 0.119} & 0.462 $\pm$ 0.125 & \add{4.21} & 0.45M \\
Ours ($\mathcal{H}$-matrix + Diffusion prior) & Hybrid & 22.99 $\pm$ 2.17 & 0.585 $\pm$ 0.103 & 0.419 $\pm$ 0.105 & \add{26.8} & 0.45M \\
\bottomrule
\end{tabular}%
}
\label{tab:ring_deconv_noisy}
\end{table*}

\subsection{Metalens aberration correction}
\label{sec:exp_metalens}

Metalenses produce complex, position-dependent PSFs that vary across the image plane, with off-axis aberrations that cannot be corrected by space-invariant deconvolution~\cite{yeo2025eigencwd}. We use the hyperbolic metalens simulator of~\cite{yeo2025eigencwd}, where the ground-truth blurred image is obtained via the full superposition integral. We use the same DIV2K dataset as in the ring deconvolution setting, converted to grayscale to reduce simulation time. We compare against EigenCWD~\cite{yeo2025eigencwd}, which approximates this integral using PSFs sampled on a sparse grid, with results reported at $5{\times}5$, $9{\times}9$, and $19{\times}19$ grid configurations.

\paragraph{Forward model accuracy}
Table~\ref{tab:metalens_fwd_model} reports how well each method approximates the full superposition integral. Forward model accuracy is measured by the relative $\ell_2$ error $\|\mathcal{H}\mathbf{x} - \mathbf{A}\mathbf{x}\|_2 \,/\, \|\mathbf{A}\mathbf{x}\|_2$, averaged over the \replace{validation}{test} set. Both EigenCWD's approximation accuracy and its blur time increase with grid density. Our learned $\mathcal{H}$-matrix achieves lower forward model error than all EigenCWD configurations while running over $1000\times$ faster than EigenCWD at $19\times19$.

\paragraph{Noiseless setting}
Table~\ref{tab:metalens_recon_noiseless} reports reconstruction quality in the noiseless setting. EigenCWD reconstruction quality improves with grid density but at rapidly increasing computational and memory cost, reaching \replace{326 s}{about $150$\,s} and 56.32M parameters at $19{\times}19$. Our $\mathcal{H}$-matrix with FISTA substantially outperforms all EigenCWD configurations\add{ and ModConv} on PSNR and SSIM, running over \replace{296x}{$400{\times}$} faster than EigenCWD at $19{\times}19$ and using over $100{\times}$ fewer parameters.

\begin{figure}[ht]
    \centering
    \includegraphics[width=\linewidth]{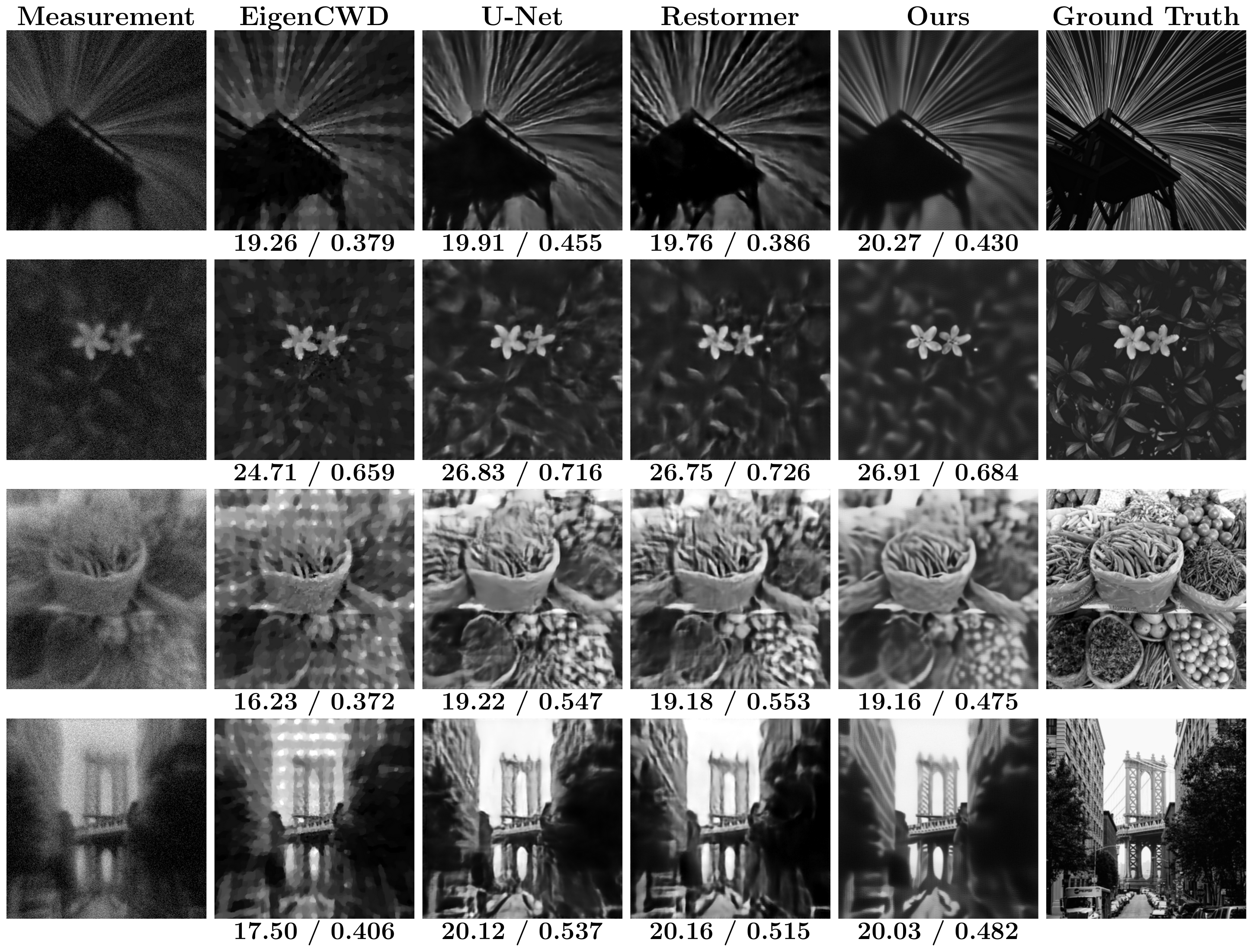}
    \caption{Qualitative comparison on metalens deconvolution with $\sigma_n=0.05$. EigenCWD ($19{\times}19$ grid) shows visible block artifacts. U-Net, Restormer, and our $\mathcal{H}$-matrix produce comparable reconstructions, with our method using significantly fewer parameters. (PSNR/SSIM are below each image.)}
    \label{fig:exps_metalens_005}
\end{figure}

\paragraph{Noisy setting}
At $\sigma_n=0.05$ (Table~\ref{tab:metalens_recon_0.05}, Figure~\ref{fig:exps_metalens_005}), EigenCWD with TV regularization shows visible block artifacts from its sparse PSF grid. Its PSNR falls well below that of all end-to-end networks. Our $\mathcal{H}$-matrix with PnP-HQS \replace{matches these end-to-end baselines}{achieves the highest PSNR of all methods, including ModConv, with SSIM comparable to the end-to-end networks,} while using far fewer parameters. The diffusion-prior variant achieves better LPIPS than PnP-HQS at slightly lower PSNR.

\begin{table*}[ht]
\centering
\begin{minipage}[t]{0.30\textwidth}
\centering
\caption{Metalens forward model accuracy and runtime.}
\label{tab:metalens_fwd_model}
\resizebox{\linewidth}{!}{%
\begin{tabular}{lccc}
\toprule
Method & Grid & Rel. $\ell_2$ $\downarrow$ & Blur (s) $\downarrow$ \\
\midrule
EigenCWD~\cite{yeo2025eigencwd} & $5\times5$   & 0.106 & \add{0.033} \\
                                & $9\times9$   & 0.081 & \add{0.184} \\
                                & $19\times19$ & 0.082 & \add{3.54}  \\
\midrule
Ours ($\mathcal{H}$-matrix)     & --           & \textbf{0.054} & \add{\textbf{0.003}} \\
\bottomrule
\end{tabular}%
}
\end{minipage}%
\hfill
\begin{minipage}[t]{0.69\textwidth}
\centering
\caption{Spatially-varying deconvolution on metalens data in the noiseless setting. EigenCWD results shown for three grid configurations.}
\label{tab:metalens_recon_noiseless}
\resizebox{\linewidth}{!}{%
\begin{tabular}{lcccccc}
\toprule
Method & Grid & PSNR (dB) $\uparrow$ & SSIM $\uparrow$ & LPIPS $\downarrow$ & Deblur (s) $\downarrow$ & \#Trainable Params \\
\midrule
EigenCWD~\cite{yeo2025eigencwd} & $5\times5$   & 19.08 $\pm$ 2.07 & 0.573 $\pm$ 0.092 & 0.263 $\pm$ 0.048 & \add{8.26}  & 3.90M  \\
                                & $9\times9$   & 22.15 $\pm$ 2.05 & 0.722 $\pm$ 0.072 & 0.175 $\pm$ 0.040 & \add{33.4}  & 12.64M \\
                                & $19\times19$ & 23.27 $\pm$ 2.08 & 0.803 $\pm$ 0.058 & \textbf{0.117 $\pm$ 0.030} & \add{150.4} & 56.32M \\
\midrule
\add{ModConv~\cite{yismaw2025efficient} + FISTA} & \add{--} & \add{23.84 $\pm$ 2.37} & \add{0.687 $\pm$ 0.068} & \add{0.293 $\pm$ 0.044} & \add{\textbf{0.04}} & \add{\textbf{0.45M}} \\
\hdashline
Ours ($\mathcal{H}$-matrix + FISTA) & -- & \textbf{27.41 $\pm$ 2.52} & \textbf{0.841 $\pm$ 0.036} & 0.139 $\pm$ 0.028 & \add{0.35} & \textbf{0.45M} \\
\bottomrule
\end{tabular}%
}
\end{minipage}
\end{table*}

\begin{table*}[ht]
\centering
\caption{Quantitative results on metalens deconvolution with measurement noise ($\sigma_n = 0.05$). (\textbf{Bold}: best, \underline{underline}: second-best.)}
\resizebox{0.9\textwidth}{!}{%
\begin{tabular}{llccccc}
\toprule
Method & Framework & PSNR (dB) $\uparrow$ & SSIM $\uparrow$ & LPIPS $\downarrow$ & \add{Time (s) $\downarrow$} & \#Trainable Params \\
\midrule
EigenCWD~\cite{yeo2025eigencwd} (Grid: $19\times19$) & Model-based & 18.34 $\pm$ 2.10 & 0.469 $\pm$ 0.099 & 0.472 $\pm$ 0.070 & \add{15.0} & 56.32M \\
\midrule
U-Net~\cite{ronneberger2015u}        & End-to-end & 22.34 $\pm$ 2.16 & \underline{0.614 $\pm$ 0.111} & 0.366 $\pm$ 0.081 & \add{0.003} & 28.95M \\
Restormer~\cite{zamir2022restormer}  & End-to-end & 22.33 $\pm$ 2.17 & \textbf{0.616 $\pm$ 0.117} & \underline{0.361 $\pm$ 0.082} & \add{0.031} & 26.12M \\
\add{NAFNet~\cite{chen2022simple}}         & \add{End-to-end} & \add{21.97 $\pm$ 2.24} & \add{0.601 $\pm$ 0.113} & \add{\textbf{0.334 $\pm$ 0.069}} & \add{0.016} & \add{17.11M} \\
\add{FourierNet~\cite{deb2022fouriernets}} & \add{End-to-end} & \add{21.71 $\pm$ 2.00} & \add{0.587 $\pm$ 0.110} & \add{0.399 $\pm$ 0.073} & \add{0.002} & \add{11.10M} \\
\midrule
\add{ModConv~\cite{yismaw2025efficient} + PnP-HQS} & \add{Hybrid} & \add{22.22 $\pm$ 2.29} & \add{0.600 $\pm$ 0.119} & \add{0.489 $\pm$ 0.106} & \add{1.11} & \add{0.45M} \\
\hdashline
Ours ($\mathcal{H}$-matrix + FISTA)            & Hybrid & 21.37 $\pm$ 1.84 & 0.441 $\pm$ 0.048 & 0.589 $\pm$ 0.072 & \add{0.51} & 0.45M \\
Ours ($\mathcal{H}$-matrix + PnP-HQS)          & Hybrid & \textbf{22.74 $\pm$ 2.33} & 0.610 $\pm$ 0.124 & 0.502 $\pm$ 0.122 & \add{5.99} & 0.45M \\
Ours ($\mathcal{H}$-matrix + Diffusion prior)  & Hybrid & \underline{22.57 $\pm$ 2.25} & 0.577 $\pm$ 0.119 & 0.432 $\pm$ 0.093 & \add{46.1} & 0.45M \\
\bottomrule
\end{tabular}%
}
\label{tab:metalens_recon_0.05}
\end{table*}

\subsection{Spatially-varying blur with pixel-wise tilt}
\label{sec:exp_turb}

This setting combines a spatially-varying blur field with a spatially correlated geometric warp. We use the static-PSF simulator of~\cite{mao2021accelerating}, which produces a per-pixel PSF field together with a spatially correlated tilt that warps the blurred output. The PSF field and tilt are fixed in advance rather than sampled per image, so each configuration defines a single deterministic forward operator. We evaluate on Places365~\cite{zhou2017places} at $512\times512$ resolution and different noise levels. At this resolution, Restormer uses a reduced configuration ($16.73$M parameters vs.\ \replace{26.13M}{$26.12$M} elsewhere; see Section~\ref{sec:supp_impl} of the supplementary material for details of the architecture).

\begin{figure}[ht]
    \centering
    \includegraphics[width=0.75\linewidth]{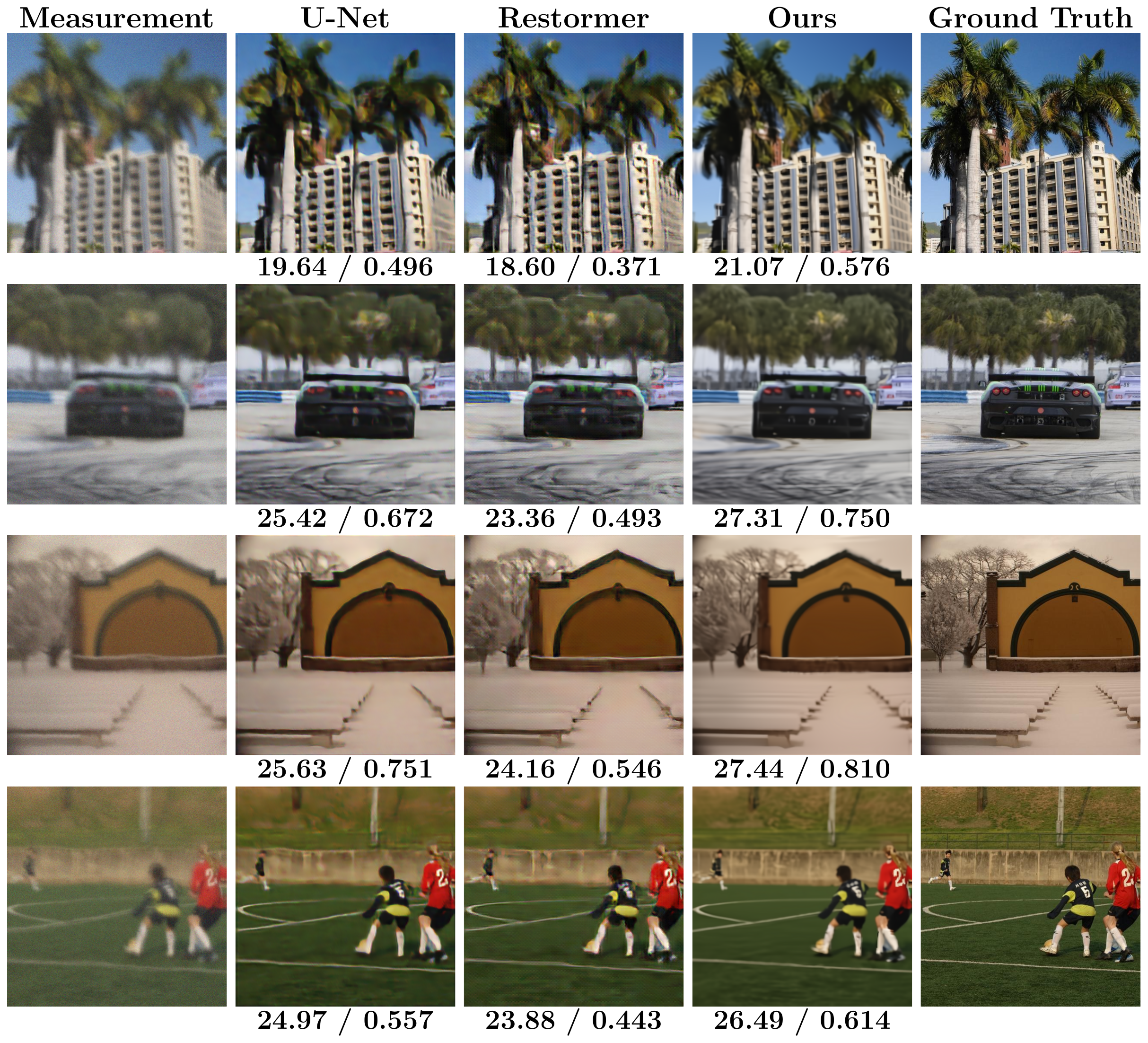}
    \caption{Qualitative comparison on spatially-varying blur and tilt with $\sigma_n=0.05$. Our $\mathcal{H}$-matrix with PnP-HQS \replace{outperforms baselines}{outperforms the end-to-end networks} while using $\sim$45$\times$ fewer parameters. (PSNR/SSIM are below each image.)}
    \label{fig:exps_turb_005}
\end{figure}

At measurement noise $\sigma_n=0.05$ (Table~\ref{tab:turb_recon_0.05}, Figure~\ref{fig:exps_turb_005}) our $\mathcal{H}$-matrix with PnP-HQS \replace{achieves the best PSNR and SSIM, ahead of U-Net by about 1.7 dB and Restormer by about 3.6 dB}{outperforms all end-to-end networks in PSNR and SSIM, by about $1.3$\,dB over the strongest, NAFNet},
while using roughly $45\times$ fewer parameters than U-Net and $25 \times$ fewer than Restormer. \add{ModConv with the same solver scores higher in PSNR and SSIM at $\sigma_n=0.05$, while our diffusion-prior variant achieves better LPIPS.} The FISTA variant reaches PSNR comparable to U-Net but with lower SSIM and higher LPIPS.

\begin{table*}[ht]
\centering
\caption{Quantitative results on spatially-varying blur and tilt with measurement noise ($\sigma_n = 0.05$). (\textbf{Bold}: best, \underline{underline}: second-best.)}
\resizebox{0.9\textwidth}{!}{%
\begin{tabular}{llccccc}
\toprule
Method & Framework & PSNR (dB) $\uparrow$ & SSIM $\uparrow$ & LPIPS $\downarrow$ & \add{Time (s) $\downarrow$} & \#Trainable Params \\
\midrule
U-Net~\cite{ronneberger2015u}        & End-to-end & 23.44 $\pm$ 3.25 & 0.730 $\pm$ 0.095 & 0.435 $\pm$ 0.112 & \add{0.030} & 28.95M \\
Restormer~\cite{zamir2022restormer}  & End-to-end & 22.28 $\pm$ 3.10 & 0.710 $\pm$ 0.099 & \underline{0.380 $\pm$ 0.091} & \add{0.192} & 16.73M \\
\add{NAFNet~\cite{chen2022simple}}         & \add{End-to-end} & \add{23.94 $\pm$ 3.49} & \add{0.752 $\pm$ 0.092} & \add{\textbf{0.344 $\pm$ 0.088}} & \add{0.041} & \add{17.11M} \\
\add{FourierNet~\cite{deb2022fouriernets}} & \add{End-to-end} & \add{22.89 $\pm$ 3.13} & \add{0.710 $\pm$ 0.099} & \add{0.431 $\pm$ 0.099} & \add{0.027} & \add{42.52M} \\
\midrule
\add{ModConv~\cite{yismaw2025efficient} + PnP-HQS} & \add{Hybrid} & \add{\textbf{25.48 $\pm$ 3.75}} & \add{\textbf{0.805 $\pm$ 0.080}} & \add{0.428 $\pm$ 0.120} & \add{15.4} & \add{0.65M} \\
\hdashline
Ours ($\mathcal{H}$-matrix + FISTA)            & Hybrid & 23.03 $\pm$ 2.72 & 0.644 $\pm$ 0.050 & 0.652 $\pm$ 0.077 & \add{1.75} & 0.65M \\
Ours ($\mathcal{H}$-matrix + PnP-HQS)          & Hybrid & \underline{25.21 $\pm$ 3.63} & \underline{0.796 $\pm$ 0.084} & 0.427 $\pm$ 0.117 & \add{21.7} & 0.65M \\
Ours ($\mathcal{H}$-matrix + Diffusion prior)  & Hybrid & 24.75 $\pm$ 3.50 & 0.779 $\pm$ 0.085 & 0.406 $\pm$ 0.096 & \add{78.6} & 0.65M \\
\bottomrule
\end{tabular}%
}
\label{tab:turb_recon_0.05}
\end{table*}

\subsection{Real lenses}
\label{sec:exp_reallens}

\add{We test our operator on real captures from the 50 mm F/1 and 100 mm F/2 concave-mirror objectives of~\cite{saragadam2026broadband}. Unlike the simulated lenses, these real shift-varying systems have rotationally asymmetric aberrations that vary across the field. For each lens, we learn the $\mathcal{H}$-matrix from 10 random-dot calibration captures. We then reconstruct a test capture not used for training with PnP-HQS. The test capture is a natural image on F/1 and a resolution chart on F/2. We compare against the SeidelConv operator of~\cite{saragadam2026broadband} and against ModConv with a matched number of parameters, both with the same solver. We also compare against NAFNet trained end-to-end. All three are trained on the same calibration captures. Reconstructions are compared with the displayed test image registered to the sensor grid. Section~\ref{sec:supp_real} of the supplementary material details the scoring protocol.}

\begin{figure*}[t]
    \centering
    \includegraphics[width=\textwidth]{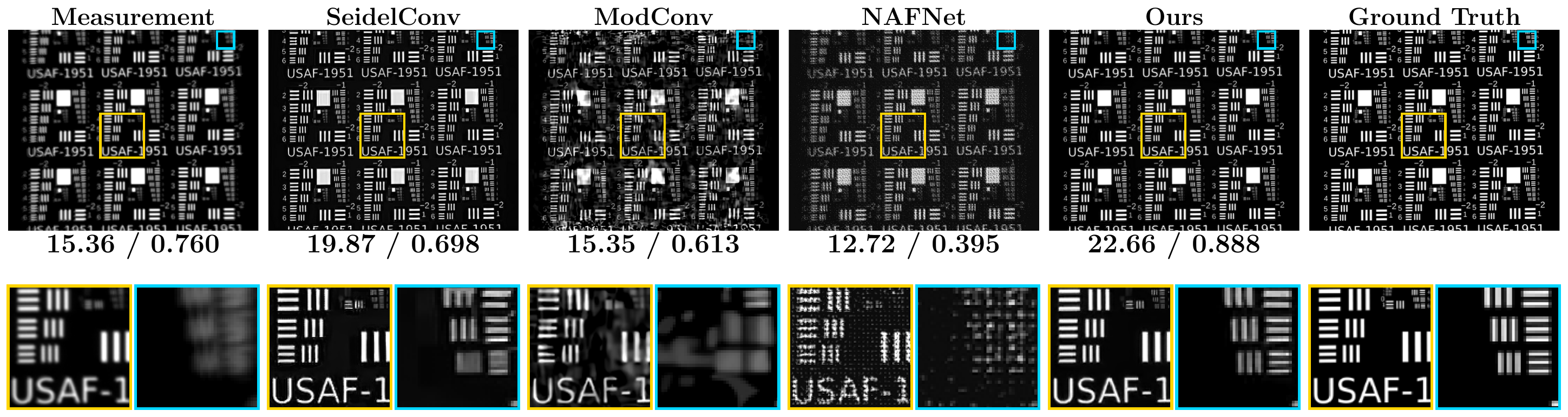}
    \caption{\add{Real-lens results on the F/2 objective. Columns show the measurement, SeidelConv~\cite{saragadam2026broadband} with PnP-HQS, ModConv, NAFNet, ours, and reference, with full-image PSNR/SSIM below each frame. In the cyan corner crop (top right), only our method resolves the smallest bar groups.}}
    \label{fig:reallens_f2}
\end{figure*}

\add{On the F/2 lens (Figure~\ref{fig:reallens_f2}), our operator achieves the highest reconstruction quality among these methods across the field, including the corners where the PSF is widest. It is also the only method that resolves the smallest bar groups there. ModConv and NAFNet perform poorly on both lenses. On F/1, our operator gives the highest PSNR and is best at the center, while SeidelConv performs better in the corners (Table~\ref{tab:supp_real_regions} of the supplementary material).}

\subsection{Ablation study}

We examine how the $\mathcal{H}$-matrix allocates capacity across its
hierarchical levels as the size of the true PSF grows. We train the
operator on four controlled imaging systems with known ground-truth
PSFs. All checkpoints share the same architecture and the same DIV2K
training images and differ only in the forward operator used to
generate the measurements. Three systems use an isotropic Gaussian PSF
with standard deviation $\sigma \in \{1.5, 3, 7\}$ applied at every
pixel, and the fourth uses an anisotropic Gaussian whose orientation
varies smoothly with position. Section~\ref{sec:supp_ablation} of the supplementary material gives the full PSF specifications and additional ablation studies.

\begin{figure}[t]
\centering
\includegraphics[width=0.8\columnwidth]{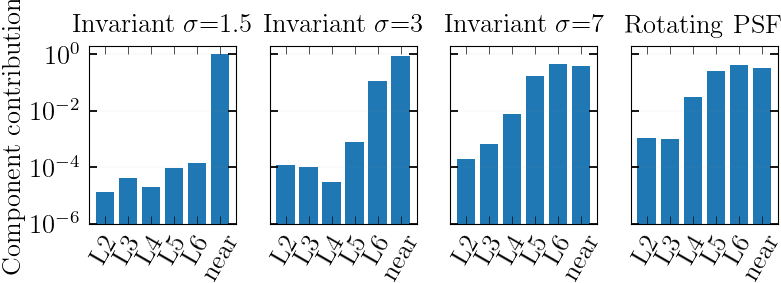}
\caption{\textbf{Per-level contribution across imaging systems.}
Relative RMS contribution of each $\mathcal{H}$-matrix component
(far-field levels $\ell=2$ through $\ell = 6$ and the near-field block) to
the operator output. The near-field carries the full operator when
the true PSF is narrow and the far-field levels start contributing from
finest to coarsest as the size of the true PSF grows.}
\label{fig:per_level_contribution}
\end{figure}

\paragraph{Hierarchical per-level contribution}
For each level component $c$ of the $\mathcal{H}$-matrix (the near-field block
or one of the far-field levels), we define its
relative contribution as
$%
    \rho_c = \frac{\| \mathcal{H}_c \mathbf{x} \|_2}{\| \mathcal{H} \mathbf{x} \|_2},
$%
where $\mathcal{H}$ is the full learned operator and $\mathcal{H}_c$
is the same operator with all components other than $c$ set to zero.
Figure~\ref{fig:per_level_contribution} reports $\rho_c$ for each
component across the four imaging systems. When the true PSF is
narrower than the finest cluster size, the entire operator is concentrated in the near-field block and the far-field levels carry no energy. As the size of the true PSF grows, the far-field levels activate from
finest to coarsest. At $\sigma=3$, level $\ell = 6$ becomes active. At
$\sigma=7$, levels $\ell = 5$ and $\ell = 6$ both carry substantial energy. For the spatially-varying system, the elongated support of the true PSF activates levels $\ell = 4$ through $\ell = 6$.

\section{Conclusion}

We presented a learned hierarchical matrix operator for spatially-varying deconvolution. Its hierarchical structure reduces application cost from $\mathcal{O}(N^4)$ to $\mathcal{O}(N^2\log N)$ while keeping parameter count up to two orders of magnitude below end-to-end baselines for the image sizes we considered. The operator $\mathcal{H}$ is linear and admits an exact adjoint $\mathcal{H}^\top$, which makes it directly compatible with classical, plug-and-play, and diffusion-based solvers without retraining. Across \replace{three distinct imaging systems}{a range of simulated and real imaging systems}, a single trained operator per system matches or outperforms application-specific forward models and end-to-end networks.

While our \hmat{} transfers across solvers and operators, its hierarchical structure is still hand-crafted. The far-field rank, the number of levels, and the coarse-grid resolution are chosen as hyperparameters rather than learned or estimated from measurement data. A promising extension is to infer this structure from the measurements through architecture search. A second direction is to condition the operator on physical parameters, so that a single parameterized $\mathcal{H}$-matrix spans a family of operators such as those produced by turbulence or microscopy under varying acquisition settings.

\section*{Acknowledgments}
This work is supported in part by the DARPA DIAL program under project HR00112490486 and NSF award 2046293.

\bibliographystyle{ieeetr}
\bibliography{ref}

\clearpage
\setcounter{section}{0}
\setcounter{figure}{0}
\setcounter{table}{0}
\setcounter{equation}{0}
\renewcommand{\thesection}{S\arabic{section}}
\renewcommand{\thefigure}{S\arabic{figure}}
\renewcommand{\thetable}{S\arabic{table}}
\renewcommand{\theequation}{S\arabic{equation}}

\section*{\large \bf Supplementary Material}

\section{Complexity Analysis}
\label{sec:supp_complexity}

We analyze the cost of applying $\mathcal{H}$ (and its adjoint
$\mathcal{H}^\top$) to an image, and the memory required to store the learned parameters. Let $r_{\max} = \max_\ell \{ r_\ell \}$ denote the maximum far-field rank across levels, $M_\ell$ the size of the far-field dictionary at level $\ell$, $S$ the coarse-grid resolution for the coefficient fields, and $p_L$ the side length of the finest cluster. 

Throughout, we assume the standard $\mathcal{H}$-matrix regime: the far-field ranks satisfy $r_\ell \le p_\ell$, the block-tree sparsity constant $S_{sp}$ and the number of near-field neighbors are bounded independently of $N$, and the finest cluster size $p_L$ is held fixed so that $L = \log_2(N/p_L) = \mathcal{O}(\log N)$.

\paragraph{Far-field cost}
At level $\ell$, the image is partitioned into $n_\ell = 4^\ell$ clusters of size $p_\ell \times p_\ell$ with $p_\ell = N/2^\ell$. Applying $\mathcal{H}^{(\ell)}$ has two components.

\emph{(i) Projection.} For each source cluster $\sigma$, the patch $\mathbf{x}_\sigma \in \mathbb{R}^{p_\ell^2}$ is projected by $\mathbf{\Phi}_\sigma^{(\ell)} \in \mathbb{R}^{r_\ell \times p_\ell^2}$ at a cost
\begin{equation}
    n_\ell \cdot r_\ell p_\ell^2
    \;=\; 4^\ell \cdot r_\ell \cdot \frac{N^2}{4^\ell}
    \;=\; r_\ell N^2 .
\end{equation}
The lifting operation by $\mathbf{\Psi}$ has the same cost.

\emph{(ii) Coupling.} The admissibility criterion guarantees that each output cluster $\tau$ interacts with at most $S_{sp}$ source clusters per level, the sparsity constant of the block cluster tree, which is independent of $\ell$ and $N$ for geometrically regular partitions~\cite{grasedyck2003construction}. The number of admissible pairs is therefore $\mathcal{O}(S_{sp}\, n_\ell) = \mathcal{O}(4^\ell)$. Each pair multiplies a vector in $\mathbb{R}^{r_\ell}$ by a coupling matrix $\mathbf{C}_{\tau\sigma}^{(\ell)} \in \mathbb{R}^{r_\ell \times
r_\ell}$, so the coupling cost at level $\ell$ is
\begin{equation}
     \mathcal{O}(4^\ell\, r_\ell^2) \;\leq\; \mathcal{O}(N^2),
\end{equation}
since $r_\ell \leq p_\ell$ implies $4^\ell r_\ell^2 \leq 4^\ell p_\ell^2
= N^2$. Summing projection and coupling across levels
$\ell = 2, \dots, L$ with $L = \log_2(N/p_L) = \mathcal{O}(\log N)$,
\begin{equation}
    T_{\text{far}} = \sum_{\ell=2}^{L}
    \mathcal{O}\!\left(r_\ell N^2 + N^2\right)
    = \mathcal{O}\!\left(r_{\max} N^2 \log N\right).
\end{equation}

\paragraph{Near-field cost} At the finest level, each output cluster has a constant number of neighbors under the admissibility criterion (at most $9$ in our case). Each near-field block multiplies a vector in $\mathbb{R}^{p_L^2}$ by a dense matrix in $\mathbb{R}^{p_L^2 \times p_L^2}$. With $\mathcal{O}(N^2 / p_L^2)$ output clusters and $\mathcal{O}(p_L^4)$ operations per cluster,
\begin{equation}
    T_{\text{near}} \;=\; \mathcal{O}(N^2 p_L^2),
\end{equation}
where $p_L = N/2^L$. Holding $p_L$ constant as $N$ varies gives
$T_{\text{near}} = \mathcal{O}(N^2)$.

Combining far- and near-field contributions,
\begin{equation}
    T_{\mathcal{H}}
    \;=\; T_{\text{far}} + T_{\text{near}}
    \;=\; \mathcal{O}\!\left(r_{\max} N^2 \log N\right),
    \label{eq:total_complexity_supp}
\end{equation}
compared with $\mathcal{O}(N^4)$ for a dense application of $\mathbf{A}$.
The adjoint $\mathcal{H}^\top$ inherits the same structure and
complexity.

\paragraph{Number of parameters} At each level $\ell$, the
$\mathbf{\Phi}$ and $\mathbf{\Psi}$ dictionaries each contain
$M_\ell r_\ell p_\ell^2$ parameters, giving 
\begin{equation}
    \sum_{\ell=2}^L 2 M_\ell r_\ell p_\ell^2
    \;=\; 2 N^2 \sum_{\ell=2}^L \frac{M_\ell r_\ell}{4^\ell}
    \;=\; \mathcal{O}(M_{\max} r_{\max} N^2),
\end{equation}
dominated by the coarsest level, where $p_\ell^2$ is largest. The coupling fields $\mathbf{G}_\delta^{(\ell)} \in \mathbb{R}^{r_\ell^2 \times S \times S}$ and the mixing weight fields $w^\Phi, w^\Psi \in \mathbb{R}^{M_\ell \times S \times S}$ live on a fixed $S \times S$ grid, so their count is independent of $N$. At the finest level, the near-field dictionary $\{\mathbf{B}_m^K\} \in \mathbb{R}^{M_{\text{near}}
\times p_L^2 \times p_L^2}$ and its displacement-indexed coefficient fields contribute
$\mathcal{O}(M_{\text{near}} p_L^4 + M_{\text{near}} n_{\text{shifts}}S^2)$ parameters, where $n_{\text{shifts}}$ is the number of admissible near-field displacements, again independent of $N$ for fixed $p_L$. The total parameter count is therefore
\begin{equation}
    P_{\mathcal{H}} \;=\; \mathcal{O}(M_{\max} r_{\max} N^2),
\end{equation}
dominated by the far-field dictionaries, with all coefficient-field and
near-field terms independent of $N$.

\section{Implementation Details}      

\label{sec:supp_impl}

\subsection{Hierarchical matrix configurations}

All settings use the same $\mathcal{H}$-matrix architecture and differ only
in the hyperparameters below. Across all settings we use admissibility
threshold $\eta = 1$, and all coefficient fields are stored on coarse grids
and evaluated by bilinear interpolation. Table~\ref{tab:hmat_configs} lists
the per-task values, where the far-field rank $r_\ell$ is given as a schedule
over the active levels.

The far-field rank grows from coarse to fine levels, reflecting that well-separated clusters interact through a smoother, lower-rank kernel. The range of active levels spans the spatial scales that carry significant
operator energy, which the per-level ablation confirms tracks the reach of the true PSF. Dictionary sizes and coarse-grid resolutions scale with image resolution, and the near-field dictionary is larger for the ring and metalens operators, whose concentrated PSFs place most of the operator in the near-field. 

\begin{table}[b]
\centering
\caption{$\mathcal{H}$-matrix configurations for each task. Ring deconvolution
and metalens aberration correction share the same configuration.}
\label{tab:hmat_configs}
\begin{tabular}{lcc}
\toprule
\makecell[l]{Operator\\(image size)} & \makecell{Ring-deconv.\ \& Metalens\\($256\times256$)} & \makecell{Blur+Tilt\\($512\times512$)} \\
\midrule
Far-field levels $\ell$                  & $2$–$6$      & $4$–$7$ \\
Far-field rank $r_\ell$                  & $1,1,1,2,2$  & $1,2,2,4$ \\
Far-field dict.\ size $M_\ell$           & 8            & 16 \\
Far-field coarse grid $S$                & 8            & 16 \\
Finest cluster $p_L$                     & 4            & 4 \\
Near-field neighbors                     & 9            & 9 \\
Near-field dict.\ size $M_{\text{near}}$ & 128          & 32 \\
Near-field coarse grid $S_{\text{near}}$ & 16           & 32 \\
\midrule
Total parameters                         & 0.45M        & 0.65M \\
\bottomrule
\end{tabular}
\end{table}

\subsection{Recovery algorithm hyperparameters}

Within each setting a single learned \(\mathcal{H}\)-matrix operator is reused across noise levels, and only the standard hyperparameters of each solver are adjusted to the measurement noise \(\sigma_n\). \replace{All iteration counts and inner-solver settings are held fixed across experiments, so the only quantities that change with noise are the regularization strength and the assumed noise level.}{Iteration counts and inner-solver settings are fixed for each solver and task, except that FISTA uses fewer iterations in the noiseless setting. The quantities that change with noise are the regularization strength and the assumed noise level.} Both PnP-HQS and DiffPIR require solving a linear data subproblem that has no closed form for the learned operator, which we handle with conjugate gradient (CG).

\paragraph{\(\mathcal{H}\)-matrix + FISTA}
The FISTA variant minimizes a Tikhonov-regularized least-squares objective, where the weight \(\lambda\) sets how strongly the reconstruction is smoothed against measurement noise and the step size is the gradient-descent step. \replace{Every run uses 100 iterations.}{Runs use $70$ iterations in the noiseless setting and $100$ in the noisy settings.}

\begin{table}[ht]
\centering
\caption{FISTA solver settings.}
\begin{tabular}{llcc}
\toprule
Setting & \(\sigma_n\) & \(\lambda\) & Step size \\
\midrule
Ring deconvolution        & 0.01 & 0.05 & 0.02 \\
Ring deconvolution        & 0.05 & 0.20 & 0.02 \\
\add{Ring deconvolution}  & \add{0} & \add{0} & \add{0.40} \\
Metalens deconvolution    & 0.05 & 0.08 & 0.40 \\
\add{Metalens deconvolution} & \add{0} & \add{0} & \add{0.40} \\
Spatially-varying blur + tilt & 0.01 & 0.05 & 0.10 \\
Spatially-varying blur + tilt & 0.05 & 0.20 & 0.10 \\
\bottomrule
\end{tabular}
\end{table}

\paragraph{\(\mathcal{H}\)-matrix + PnP-HQS}
PnP-HQS~\cite{zhang2021plug} alternates a least-squares data update with a denoising step, where the penalty \(\mu\) is the half-quadratic-splitting weight balancing the two terms and is held fixed, while the denoiser noise level decays geometrically from \(\sigma_{\text{start}}\) to \(\sigma_{\text{end}}\) with \(\sigma_{\text{end}}\) set near the measurement noise. \replace{Each run uses 100 outer iterations and 10 CG iterations for the data update.}{Each run uses $10$ CG iterations for the data update, with $50$ outer iterations on ring deconvolution and $100$ on the other tasks.}

\begin{table}[ht]
\centering
\caption{PnP-HQS solver settings.}
\begin{tabular}{llccc}
\toprule
Setting & \(\sigma_n\) & \(\mu\) & \(\sigma_{\text{start}}\) & \(\sigma_{\text{end}}\) \\
\midrule
Ring deconvolution        & 0.01 & 0.005 & 0.20 & 0.03 \\
Ring deconvolution        & 0.05 & 0.08 & 0.20 & 0.075 \\
Metalens deconvolution    & 0.05 & 0.10 & 0.08 & 0.075 \\
Spatially-varying blur + tilt & 0.01 & 0.02 & 0.10 & 0.060 \\
Spatially-varying blur + tilt & 0.05 & 0.05 & 0.15 & 0.110 \\
\bottomrule
\end{tabular}
\end{table}

\paragraph{\(\mathcal{H}\)-matrix + DiffPIR}
DiffPIR~\cite{zhu2023denoising} runs reverse diffusion with a proximal data-fidelity step, where \(\sigma_{\text{noise}}\) is the assumed measurement noise, \(\lambda\) scales the data-fidelity weight \(\rho_t=\lambda\sigma_{\text{noise}}^2/\sigma_t^2\), and \(\zeta\) controls sampling stochasticity. All runs use 100 sampling steps, \(\zeta=1.0\), and 30 CG iterations for the proximal step, so only \(\sigma_{\text{noise}}\) and \(\lambda\) vary.

\begin{table}[ht]
\centering
\caption{DiffPIR solver settings.}
\begin{tabular}{llcc}
\toprule
Setting & \(\sigma_n\) & \(\sigma_{\text{noise}}\) (assumed) & \(\lambda\) \\
\midrule
Ring deconvolution        & 0.01 & 0.01 & 3.5 \\
Ring deconvolution        & 0.05 & 0.05 & 3.5 \\
Metalens deconvolution    & 0.05 & 0.12 & 1.0 \\
Spatially-varying blur + tilt & 0.01 & 0.05 & 3.5 \\
Spatially-varying blur + tilt & 0.05 & 0.05 & 3.5 \\
\bottomrule
\end{tabular}
\end{table}

\subsection{Forward models and data generation}

\paragraph{Ring deconvolution}
Ring convolution models a rotationally symmetric optical system whose PSF depends only on radial distance from the optical axis up to rotation, so the forward operator is fixed by a one-dimensional stack of radial PSFs rather than a dense per-pixel PSF field. We follow the simulation pipeline of~\cite{kohli2025ring}. The radial PSFs are synthesized from a fixed set of Seidel aberration coefficients (spherical aberration, coma, astigmatism, field curvature, distortion, and defocus), and the same set is applied to every image, so the configuration yields a single deterministic forward operator. For an $N\times N$ image, the stack holds $N$ radial PSFs stored in the rotational Fourier domain. A blurred measurement is formed by transforming the image into polar coordinates, taking the angular Fourier transform, multiplying each radius by its rotational Fourier PSF weighted by the polar integration area, and mapping the result back to Cartesian coordinates. We use the DIV2K dataset~\cite{agustsson2017ntire} at $256\times256$ resolution with \replace{256 training and 100 validation images}{$512$ training and $100$ test images}, under a noiseless setting and additive Gaussian noise $\sigma_n\in\{0.01,0.05\}$.

\paragraph{Metalens}
Metalens imaging produces a position-dependent PSF that varies continuously across the image plane and cannot be reduced to a single radial profile. We use the hyperbolic metalens simulator of~\cite{yeo2025eigencwd}. The lens is a circular aperture of diameter $200\,\mu\mathrm{m}$ with a hyperbolic phase profile, focal length $173\,\mu\mathrm{m}$, wavelength $740\,\mathrm{nm}$, and pixel pitch $0.4\,\mu\mathrm{m}$ on a $601\times601$ simulation grid, with point sources placed at an object distance of $2\,\mathrm{m}$. Each PSF is obtained by propagating the field transmitted through the lens to the sensor plane with the scaled band-limited angular spectrum method, taking its squared modulus, and normalizing the result to unit sum. The ground-truth measurement is the full superposition integral, which accumulates a distinct $121\times121$ PSF at every object point and exploits the symmetries of the rotationally symmetric lens. We use the DIV2K dataset~\cite{agustsson2017ntire} converted to grayscale at $256\times256$ resolution \replace{with 256 training and 100 validation images, under}{with $100$ test images. The learned operators are trained on $256$ images and the end-to-end networks on $512$. We evaluate under} a noiseless setting and additive Gaussian noise $\sigma_n=0.05$. The same simulator generates the sparse point-source PSF grids that calibrate the EigenCWD baseline~\cite{yeo2025eigencwd}, and we report this baseline at the $5\times5$, $9\times9$, and $19\times19$ grid configurations.

\paragraph{Spatially-varying blur+tilt}
This setting combines a spatially-varying blur field with a spatially correlated geometric warp, making it a stress test for any forward operator that aims to handle both photometric and geometric degradations within a single linear model. We use the static-PSF simulator of~\cite{mao2021accelerating} as our data generator. The forward process is parameterized by the aperture diameter $D=0.15$, Fried parameter $r_0=0.05$ ($D/r_0=3$), propagation distance $L=1000$, and spatial correlation strength $\kappa=-0.1$, which controls the smoothness of the PSF field across the image plane. From $(D,r_0,L,\kappa)$, the simulator builds a Zernike-coefficient field on a $16\times16$ coarse grid, upsamples it to image resolution, maps it through a phase-to-space transform into a per-pixel PSF dictionary representation, and applies a correlated tilt displacement field that warps the blurred output via bilinear resampling. The PSFs and tilts are generated using fixed random seeds, so the chosen parameter setting yields a deterministic forward operator. We evaluate on the Places365 dataset~\cite{zhou2017places} at $512\times512$ resolution\add{, using $256$ training and $128$ test scenes,} with additive Gaussian noise $\sigma_n\in\{0.01,0.05\}$.

\subsection{Baseline methods and architectures}

\paragraph{Model-based baselines}
Wiener deconvolution treats the system as shift-invariant and applies a single Fourier-domain inverse filter built from the on-axis PSF. \add{In the noisy settings, it is solved iteratively with total-variation and $\ell_2$ regularization using the solver of~\cite{kohli2025ring}.} Blind deconvolution estimates one PSF together with the image directly from the blurred input without any calibration. Ring Deconvolution~\cite{kohli2025ring} solves the locally rotationally invariant inverse problem with the calibrated radial PSF stack through an iterative solver with total-variation and $\ell_2$ regularization. EigenCWD~\cite{yeo2025eigencwd} forms an eigen-PSF basis by eigendecomposition of the PSFs sampled on an $n\times n$ grid of point sources and interpolates the per-component coefficient maps across the image plane with a thin-plate-spline radial basis function. It reconstructs by half-quadratic splitting with total-variation regularization, and we run it at the $5\times5$, $9\times9$, and $19\times19$ grids.

\paragraph{\add{End-to-end baselines}}
DeepRD~\cite{kohli2025ring} is a network conditioned on the estimated Seidel coefficients that maps the measurement directly to a reconstruction ($25.67$M parameters). U-Net~\cite{ronneberger2015u} is an encoder-decoder with skip connections. Its encoder has four downsampling stages with feature widths $64$, $128$, $256$, and $512$ and a $1024$-channel bottleneck, and each stage applies two $3\times3$ convolutions with batch normalization and ReLU. The decoder mirrors the encoder with bilinear upsampling and skip connections. A final $1\times1$ projection and a $7\times7$ refinement convolution produce the output, for a total of $28.95$M parameters. Restormer~\cite{zamir2022restormer} uses the transformer architecture of the original work, with feature dimension $48$, block counts $[4,6,6,8]$, and attention heads $[1,2,4,8]$. We train it from scratch with no pretrained weights. \delete{Optimization uses an $\ell_2$ loss and the Adam optimizer.} The two settings differ only in the feed-forward expansion factor and the number of refinement blocks. The $256\times256$ ring and metalens setting uses an expansion factor of $2.66$ and four refinement blocks ($26.12$M parameters). The $512\times512$ blur and tilt setting reduces these to an expansion factor of $1$ and two refinement blocks to lower the memory footprint ($16.73$M parameters). U-Net and Restormer process each color channel independently, so grayscale inputs use one channel and color inputs are handled channel by channel. U-Net and Restormer are trained from scratch separately for each forward model and noise level.

\add{NAFNet~\cite{chen2022simple} uses the official width-32 configuration, with encoder blocks $[1,1,1,28]$, one middle block, and decoder blocks $[1,1,1,1]$ ($17.11$M parameters). FourierNet~\cite{deb2022fouriernets} applies a learned Fourier-domain convolution with $20$ output channels, followed by three $11\times11$ convolutions. Its Fourier kernel spans the padded image, so its size grows with the image. This gives $11.10$M parameters at $256\times256$ and $42.52$M at $512\times512$. Both use a single input and output channel, like U-Net and Restormer, and are trained from scratch for each forward model and noise level.} 

\paragraph{\add{Hybrid baseline}} \add{ModConv~\cite{yismaw2025efficient} models the forward operator as a sum of convolutions, each with spatially-varying weights applied before and after the convolution. We size it so that its parameter count matches ours or slightly exceeds it. It uses $8$ kernels of size $33\times33$ on ring deconvolution, $8$ of size $81\times81$ on metalens, and $11$ of size $33\times33$ on blur and tilt. Its weight maps are stored on $171\times171$, $163\times163$, and $174\times174$ grids. Like our operator, it is trained through unrolled FISTA and used with the same solvers.}

\subsection[Training and evaluation protocol]{\add{Training and evaluation protocol}}
\label{sec:supp_protocol}

\paragraph{\add{Data splits and checkpoint selection}}
\add{Each simulated task uses separate training, held-out, and test images. For ring deconvolution, all learned models are trained on $512$ DIV2K training images. The remaining $288$ DIV2K training images form the held-out set, and the $100$ DIV2K validation images form the test set. For metalens aberration correction, the learned operators are trained on $256$ DIV2K images and the end-to-end networks on $512$. A further $32$ DIV2K training images form the held-out set, and $100$ images form the test set. For spatially-varying blur and tilt, all models are trained on $256$ Places365 scenes, with $128$ further scenes held out and $128$ test scenes. For every learned model, we report the checkpoint with the highest PSNR on the held-out set.}

\paragraph{\add{Real lenses}}
\add{On the 50\,mm F/1 and 100\,mm F/2 concave-mirror objectives of~\cite{saragadam2026broadband}, only the ten calibration captures are available, so there is no held-out set. All real-lens models are trained on all ten captures and evaluated at the last epoch. The one exception is NAFNet on the F/2 lens. It diverged late in training and is evaluated at the epoch that best fits the calibration captures. To check this protocol for our operator, we also train on eight captures and select the checkpoint on the remaining two. This gives $23.30$\,dB on F/1 and $22.57$\,dB on F/2, against $23.18$\,dB and $22.66$\,dB when training on all ten.}

\paragraph{\add{Optimization and loss}}
\add{All models are trained with Adam using default parameters, no weight decay, gradient clipping at norm $1$, and a constant learning rate. Every model is trained for at most $1000$ epochs. The training loss is
\begin{equation}
\mathcal{L} = \mathrm{MSE}(\hat{\mathbf{x}},\mathbf{x}) + \alpha_1\big(1-\mathrm{SSIM}(\hat{\mathbf{x}},\mathbf{x})\big) + \alpha_2\,\mathrm{LPIPS}(\hat{\mathbf{x}},\mathbf{x}),
\label{eq:supp_loss}
\end{equation}
where $\hat{\mathbf{x}}$ is the reconstruction and $\mathbf{x}$ is the ground truth. For the learned operators, $\hat{\mathbf{x}}$ is the final iterate of the unrolled FISTA.}

\add{The learned operators are trained through unrolled FISTA with step size $0.4$, using $60$ iterations on ring deconvolution and metalens and $25$ on blur and tilt. They use a learning rate of $8\times10^{-4}$ and batch size $16$ on ring deconvolution and metalens, and $5\times10^{-4}$ and $8$ on blur and tilt. For blur and tilt, both operators are first trained for $40$ epochs on the forward error alone.}

\add{For our operator, $(\alpha_1,\alpha_2)$ is $(0.01, 0.02)$ on metalens and $(1, 0)$ on blur and tilt. Our ring operator is fine-tuned from an earlier stage on the same images. That stage uses $(\alpha_1,\alpha_2)=(1, 0.2)$, $40$ unrolled iterations, and batch size $32$. ModConv~\cite{yismaw2025efficient} uses the metalens weights on both ring deconvolution and metalens, and the blur and tilt weights on blur and tilt.}

\add{The end-to-end networks use $\alpha_1=0.5$ and $\alpha_2=0.02$. Their learning rates are $8\times10^{-4}$ for U-Net, $2\times10^{-4}$ for Restormer, $10^{-3}$ for NAFNet, and $10^{-4}$ for FourierNet. On blur and tilt, U-Net and Restormer use $5\times10^{-4}$ and $10^{-4}$. The batch size is $4$ on ring deconvolution and metalens and $1$ on blur and tilt, except for Restormer, which uses $1$ or $2$. DeepRD uses the released pretrained network of~\cite{kohli2025ring}.}

\paragraph{\add{Seeds and reported statistics}}
\add{The ring deconvolution and metalens simulators are deterministic. The blur and tilt operator is a single draw generated with fixed seeds. Test noise and diffusion sampling use a generator seeded with zero, so every evaluation is repeatable. Each reported model comes from a single training run. The $\pm$ values in all tables give the standard deviation across test images within that run.}

\section{Additional Results}         

\subsection{Ring deconvolution}

\add{Table~\ref{tab:ring_noiseless} reports ring deconvolution in the noiseless setting. The end-to-end networks other than DeepRD are trained only for the noisy settings. Wiener deconvolution performs poorly because its shift-invariant PSF ignores the spatially-varying blur. Blind deconvolution is the weakest baseline, since estimating the PSF and the image jointly without spatial structure is severely ill-posed. DeepRD replaces the iterative solver with a Seidel-conditioned network and trails the iterative methods.}

\add{Ring Deconvolution~\cite{kohli2025ring} solves the full locally rotationally invariant inverse problem with the calibrated PSF stack. It gives the best SSIM but takes $87$\,s per image. Our $\mathcal{H}$-matrix with FISTA gives the highest PSNR with about $150\times$ fewer parameters than Ring Deconvolution. ModConv~\cite{yismaw2025efficient} gives the best LPIPS.}

\begin{table*}[t]
\centering
\caption{\add{Quantitative results on ring deconvolution in the noiseless setting. Time is seconds per image on one RTX 6000 Ada GPU. \textbf{Bold} indicates the best result, and \underline{underline} indicates the second best.}}
\label{tab:ring_noiseless}
\resizebox{0.9\textwidth}{!}{%
\add{%
\begin{tabular}{llccccc}
\toprule
Method & Framework & PSNR (dB) $\uparrow$ & SSIM $\uparrow$ & LPIPS $\downarrow$ & Time (s) & \#Trainable Params \\
\midrule
Wiener deconvolution (invariant)        & Model-based & 21.07 $\pm$ 2.50 & 0.782 $\pm$ 0.056 & 0.386 $\pm$ 0.100 & 0.004 & 0.066M \\
Blind deconvolution                     & Model-based & 14.22 $\pm$ 1.51 & 0.663 $\pm$ 0.046 & 0.519 $\pm$ 0.089 & 1.02  & --     \\
Ring Deconvolution~\cite{kohli2025ring} & Model-based & \underline{26.47 $\pm$ 2.97} & \textbf{0.871 $\pm$ 0.047} & 0.285 $\pm$ 0.102 & 87.0 & 67.24M \\
\midrule
DeepRD~\cite{kohli2025ring}             & End-to-end  & 18.83 $\pm$ 2.18 & 0.718 $\pm$ 0.069 & 0.426 $\pm$ 0.095 & 1.99  & 25.67M \\
\midrule
ModConv~\cite{yismaw2025efficient} + FISTA & Hybrid   & 26.39 $\pm$ 2.64 & 0.803 $\pm$ 0.060 & \textbf{0.168 $\pm$ 0.049} & 0.13 & 0.45M \\
Ours ($\mathcal{H}$-matrix + FISTA)     & Hybrid      & \textbf{26.96 $\pm$ 2.67} & \underline{0.835 $\pm$ 0.057} & \underline{0.222 $\pm$ 0.075} & 0.51 & 0.45M \\
\bottomrule
\end{tabular}}}
\end{table*}

\begin{figure*}[tb]
    \centering
    \includegraphics[width=\linewidth]{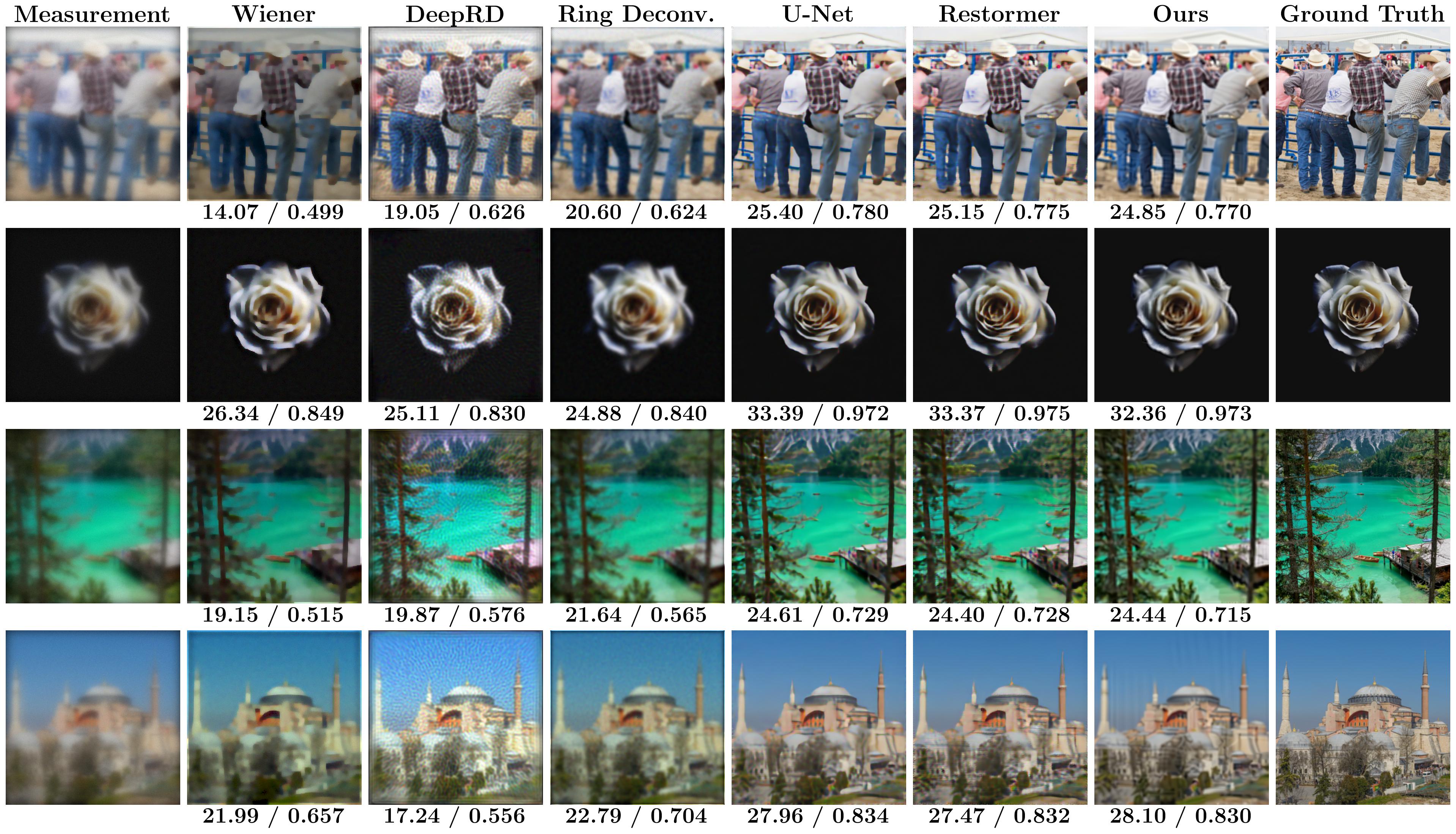}
    \caption{Qualitative comparison on ring deconvolution at measurement noise \(\sigma_n = 0.01\). Each column shows one method alongside the measurement and ground truth, and PSNR and SSIM are reported below every reconstruction.}

    \label{fig:exps_ring_deconv_001}
\end{figure*}

Table~\ref{tab:ring_deconv_noisy_001} and
Figure~\ref{fig:exps_ring_deconv_001} report ring deconvolution at
$\sigma_n=0.01$. This lower-noise regime favors the end-to-end networks,
which fit the training distribution directly\replace{, and U-Net and Restormer give the best PSNR and SSIM.}{. U-Net gives the best PSNR and SSIM, and NAFNet gives the best LPIPS.} Our PnP-HQS variant \replace{stays within about 0.2 dB of U-Net}{is second in PSNR, within about $0.1$\,dB of U-Net,} while using roughly $60\times$ fewer parameters and without retraining the operator for the noise level.

\subsection{Spatially-varying blur and tilt}

\begin{figure}[tb]
    \centering
    \includegraphics[width=0.8\linewidth]{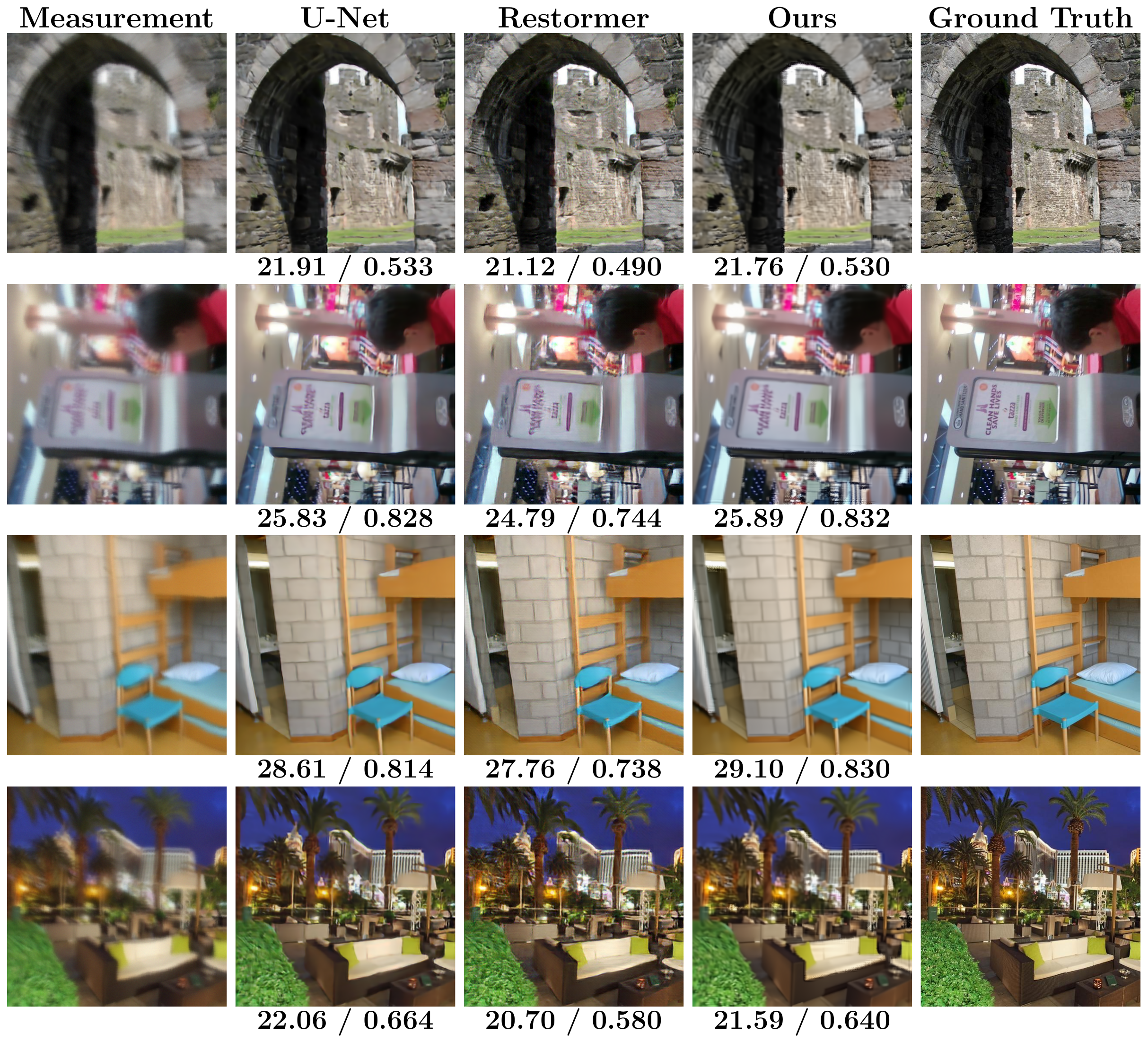}
    \caption{Qualitative comparison on spatially-varying blur and tilt with $\sigma_n=0.01$. Our PnP-HQS variant remains competitive with U-Net at significantly lower parameter cost. PSNR/SSIM are reported below each reconstruction.}
    \label{fig:exps_turb_001}
\end{figure}

Table~\ref{tab:turb_recon_0.01} and Figure~\ref{fig:exps_turb_001} report spatially-varying blur and tilt at $\sigma_n=0.01$. \replace{Our PnP-HQS variant achieves the best PSNR and SSIM, ahead of U-Net by about 0.3 dB and consistent with the sigma = 0.05 results in the main paper, while Restormer attains the best LPIPS. The advantage holds at this lower noise level using roughly 45x fewer parameters.}{ModConv~\cite{yismaw2025efficient} with PnP-HQS gives the best PSNR, as in the $\sigma_n=0.05$ results in Table~\ref{tab:turb_recon_0.05}. Its weighted sum of convolutions matches the form of the blur in this simulator. NAFNet gives the best SSIM and LPIPS. Our PnP-HQS variant is within about $0.2$\,dB of NAFNet and ahead of U-Net by about $0.3$\,dB, with roughly $45\times$ fewer parameters than U-Net.}

\begin{table*}[t]
\centering
\caption{Quantitative results on ring deconvolution with measurement noise ($\sigma_n = 0.01$). \add{Time is seconds per image on one RTX 6000 Ada GPU.} \textbf{Bold} indicates the best result; \underline{underline} indicates the second-best.}
\resizebox{0.9\textwidth}{!}{%
\begin{tabular}{llccccc}
\toprule
Method & Framework & PSNR (dB) $\uparrow$ & SSIM $\uparrow$ & LPIPS $\downarrow$ & \add{Time (s)} & \#Trainable Params \\
\midrule
Wiener deconvolution (invariant)        & Model-based & 17.14 $\pm$ 3.42 & 0.560 $\pm$ 0.115 & 0.421 $\pm$ 0.096 & \add{1.91} & 0.066M \\
Blind deconvolution                     & Model-based & 18.60 $\pm$ 1.70 & 0.463 $\pm$ 0.075 & 0.515 $\pm$ 0.106 & \add{2.77} & --     \\
Ring Deconvolution~\cite{kohli2025ring} & Model-based & 21.09 $\pm$ 1.75 & 0.638 $\pm$ 0.107 & 0.508 $\pm$ 0.097 & \add{85.6} & 67.24M \\
\midrule
DeepRD~\cite{kohli2025ring}             & End-to-end  & 19.28 $\pm$ 2.12 & 0.606 $\pm$ 0.065 & 0.510 $\pm$ 0.103 & \add{3.52} & 25.67M \\
U-Net~\cite{ronneberger2015u}           & End-to-end  & \textbf{26.13 $\pm$ 2.52} & \textbf{0.791 $\pm$ 0.073} & 0.261 $\pm$ 0.107 & \add{0.006} & 28.95M \\
Restormer~\cite{zamir2022restormer}     & End-to-end  & 25.96 $\pm$ 2.55 & \underline{0.789 $\pm$ 0.073} & \underline{0.196 $\pm$ 0.074} & \add{0.064} & 26.12M \\
\add{NAFNet~\cite{chen2022simple}}      & \add{End-to-end} & \add{25.84 $\pm$ 2.48} & \add{\underline{0.789 $\pm$ 0.072}} & \add{\textbf{0.190 $\pm$ 0.071}} & \add{0.025} & \add{17.11M} \\
\add{FourierNet~\cite{deb2022fouriernets}} & \add{End-to-end} & \add{25.32 $\pm$ 2.12} & \add{0.778 $\pm$ 0.072} & \add{0.255 $\pm$ 0.101} & \add{0.007} & \add{11.10M} \\
\midrule
\add{ModConv~\cite{yismaw2025efficient} + FISTA}   & \add{Hybrid} & \add{23.10 $\pm$ 2.49} & \add{0.618 $\pm$ 0.102} & \add{0.428 $\pm$ 0.079} & \add{0.19} & \add{0.45M} \\
\add{ModConv~\cite{yismaw2025efficient} + PnP-HQS} & \add{Hybrid} & \add{25.73 $\pm$ 2.34} & \add{0.752 $\pm$ 0.053} & \add{0.338 $\pm$ 0.097} & \add{1.32} & \add{0.45M} \\
\hdashline
Ours ($\mathcal{H}$-matrix + FISTA)          & Hybrid & 22.25 $\pm$ 2.38 & 0.577 $\pm$ 0.103 & 0.519 $\pm$ 0.085 & \add{0.74} & 0.45M \\
Ours ($\mathcal{H}$-matrix + PnP-HQS)        & Hybrid & \underline{26.06 $\pm$ 2.52} & 0.788 $\pm$ 0.075 & 0.329 $\pm$ 0.103 & \add{4.22} & 0.45M \\
Ours ($\mathcal{H}$-matrix + Diffusion prior) & Hybrid & 25.72 $\pm$ 2.34 & 0.752 $\pm$ 0.061 & 0.279 $\pm$ 0.084 & \add{27.7} & 0.45M \\
\bottomrule
\end{tabular}%
}
\label{tab:ring_deconv_noisy_001}
\end{table*}

\begin{table*}[t]
\centering
\caption{Quantitative results on joint spatially-varying blur and tilt with measurement noise ($\sigma_n = 0.01$). \add{Time is seconds per image on one RTX 6000 Ada GPU.} \textbf{Bold} indicates the best result; \underline{underline} indicates the second-best.}
\resizebox{0.9\textwidth}{!}{%
\begin{tabular}{llccccc}
\toprule
Method & Framework & PSNR (dB) $\uparrow$ & SSIM $\uparrow$ & LPIPS $\downarrow$ & \add{Time (s)} & \#Trainable Params \\
\midrule
U-Net~\cite{ronneberger2015u}        & End-to-end & 25.13 $\pm$ 3.34 & 0.829 $\pm$ 0.059 & 0.323 $\pm$ 0.089 & \add{0.030} & 28.95M \\
Restormer~\cite{zamir2022restormer}  & End-to-end & 24.39 $\pm$ 3.44 & 0.821 $\pm$ 0.064 & \underline{0.255 $\pm$ 0.067} & \add{0.192} & 16.73M \\
\add{NAFNet~\cite{chen2022simple}}   & \add{End-to-end} & \add{\underline{25.59 $\pm$ 3.72}} & \add{\textbf{0.852 $\pm$ 0.059}} & \add{\textbf{0.231 $\pm$ 0.067}} & \add{0.041} & \add{17.11M} \\
\add{FourierNet~\cite{deb2022fouriernets}} & \add{End-to-end} & \add{23.66 $\pm$ 3.09} & \add{0.780 $\pm$ 0.078} & \add{0.353 $\pm$ 0.081} & \add{0.027} & \add{42.52M} \\
\midrule
\add{ModConv~\cite{yismaw2025efficient} + FISTA}   & \add{Hybrid} & \add{24.93 $\pm$ 3.46} & \add{0.795 $\pm$ 0.059} & \add{0.452 $\pm$ 0.090} & \add{1.14} & \add{0.65M} \\
\add{ModConv~\cite{yismaw2025efficient} + PnP-HQS} & \add{Hybrid} & \add{\textbf{25.94 $\pm$ 3.85}} & \add{\underline{0.843 $\pm$ 0.063}} & \add{0.414 $\pm$ 0.116} & \add{15.4} & \add{0.65M} \\
\hdashline
Ours ($\mathcal{H}$-matrix + FISTA)            & Hybrid & 24.64 $\pm$ 3.38 & 0.798 $\pm$ 0.062 & 0.442 $\pm$ 0.078 & \add{1.74} & 0.65M \\
Ours ($\mathcal{H}$-matrix + PnP-HQS)          & Hybrid & 25.39 $\pm$ 3.72 & 0.841 $\pm$ 0.065 & 0.384 $\pm$ 0.104 & \add{21.7} & 0.65M \\
Ours ($\mathcal{H}$-matrix + Diffusion prior)  & Hybrid & 25.03 $\pm$ 3.67 & 0.786 $\pm$ 0.089 & 0.438 $\pm$ 0.124 & \add{77.0} & 0.65M \\
\bottomrule
\end{tabular}%
}
\label{tab:turb_recon_0.01}
\end{table*}

\subsection[Comparison with the exact operator]{\add{Comparison with the exact operator}}

\label{sec:supp_exactop}

\add{For ring deconvolution, the exact forward operator is available. It is the ring convolution of~\cite{kohli2025ring} with the same radial PSF stack that generates the measurements. We replace our learned operator with this exact operator and keep the same solver. Table~\ref{tab:supp_exactop} reports the noiseless setting with FISTA and the noisy setting at $\sigma_n=0.05$ with PnP-HQS. Both FISTA runs use $70$ iterations. For the exact operator, we use step size $1/\|\mathbf{A}\|_2^2$ and select $\lambda=3\times10^{-4}$ on five held-out images. PnP-HQS uses the same settings for both operators. Our operator comes close to the exact operator in PSNR and SSIM. It achieves better LPIPS in the noiseless setting. Our operator is also more than an order of magnitude faster than the exact operator under both solvers. It uses about two orders of magnitude fewer parameters, since the exact operator stores the full calibrated PSF stack.}

\begin{table}[t]
\centering
\caption{\add{Ring deconvolution with the exact ring convolution operator and with our learned operator under the same solver. Metrics are computed against the ground-truth images.}}
\label{tab:supp_exactop}
\add{%
\resizebox{0.8\columnwidth}{!}{%
\begin{tabular}{llccccc}
\toprule
Setting & Operator & PSNR (dB) $\uparrow$ & SSIM $\uparrow$ & LPIPS $\downarrow$ & Time (s) & Params \\
\midrule
Noiseless, FISTA        & Exact & 27.61 & 0.850 & 0.324 & 12.04 & 67.24M \\
                        & Ours  & 26.96 & 0.835 & 0.222 & 0.51  & 0.45M \\
\midrule
$\sigma_n=0.05$, PnP-HQS & Exact & 23.80 & 0.678 & 0.435 & 91.15 & 67.24M \\
                         & Ours  & 23.48 & 0.645 & 0.462 & 4.21  & 0.45M \\
\bottomrule
\end{tabular}}}
\end{table}

\add{We also measure how closely each learned operator reproduces the exact forward model on natural images. For each of the $100$ test images, we compute the relative error between the learned forward output and the exact output. As a reference, we also compare the image itself with the exact output, which corresponds to ignoring the blur. Both learned operators are far closer to the exact operator than ignoring the blur. Ours is the closer of the two (Table~\ref{tab:supp_ring_fwd_error}).}

\begin{table}[t]
\centering
\caption{\add{Forward-model accuracy on ring deconvolution. Each operator output is compared with the exact operator output on the $100$ test images. The identity row compares the image itself with the exact output.}}
\label{tab:supp_ring_fwd_error}
\add{%
\begin{tabular}{lc}
\toprule
Operator & Relative error $\downarrow$ \\
\midrule
Identity (no blur)                     & 0.251 $\pm$ 0.084 \\
ModConv~\cite{yismaw2025efficient}     & 0.094 $\pm$ 0.042 \\
Ours                                   & \textbf{0.077 $\pm$ 0.038} \\
\bottomrule
\end{tabular}}
\end{table}

\subsection[Resolution analysis]{\add{Resolution analysis}}
\label{sec:supp_resolution}

\begin{figure}[t]
\centering
\includegraphics[width=0.3\columnwidth]{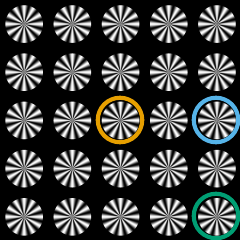}
\caption{\add{\textbf{Sector-star layout.} Circles mark the stars at the center (orange), mid-field (blue), and corner (green).}}
\label{fig:supp_star_target}
\end{figure}

\add{To evaluate the spatial resolution of the reconstructions, we use a $5\times5$ grid of sector stars on a $256\times256$ image, shown in Figure~\ref{fig:supp_star_target}. The noiseless measurement is generated using the exact ring convolution operator. We reconstruct the target from this measurement with FISTA, once with the exact operator and once with ours, using the same settings as in the comparison with the exact operator. Along a circle of radius $r$, each star varies sinusoidally with $12$ cycles. The modulation transfer function (MTF) at radius $r$ is the contrast of this sinusoid in the reconstruction divided by its contrast in the ground truth. The corresponding spatial frequency is $12/(2\pi r)$ line pairs per pixel.}

\begin{figure*}[t]
\centering
\includegraphics[width=0.95\textwidth]{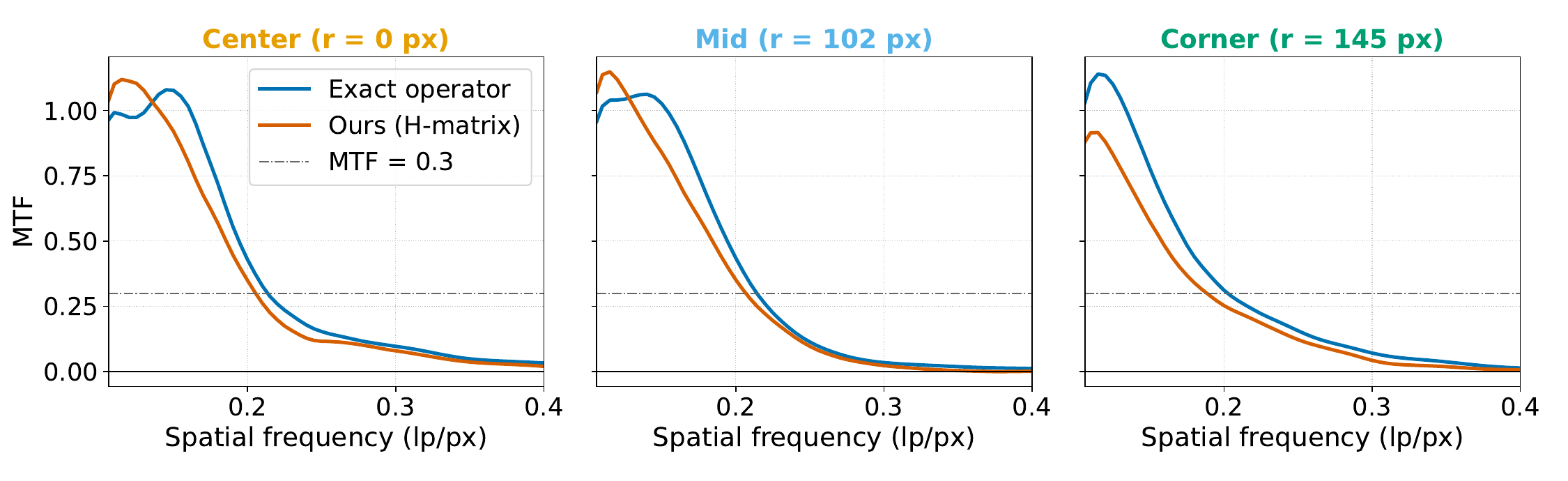}
\caption{\add{\textbf{MTF of the reconstructions.} MTF with the exact operator and ours at the center, mid-field, and corner stars of Figure~\ref{fig:supp_star_target}.}}
\label{fig:supp_star_mtf}
\end{figure*}

\add{Figure~\ref{fig:supp_star_mtf} shows the MTF at the center, mid-field, and corner of the image. At every position, the MTF of our reconstruction closely follows that of the exact operator, with a small gap at the image corners. Thus, our operator preserves nearly the same spatial resolution as the exact operator across the field of view.}

\subsection[Real lenses]{\add{Real lenses}}
\label{sec:supp_real}

\add{On the real lenses, we train our operator on the dot captures alone. The only loss is the forward error between $\mathcal{H}(\mathbf{x})$ and the captured dots, where $\mathbf{x}$ is the displayed dot pattern. The operator is initialized near the identity, and its factors are kept nonnegative after every step. Training uses batch size $2$ and a learning rate of $10^{-3}$. It runs for $1000$ epochs on eight captures and then for another $1000$ epochs on all ten. The operator has $1.79$M parameters on F/1 and $1.72$M on F/2.}

\add{ModConv uses $256$ kernels of size $61\times61$ with weight maps on a $40\times40$ grid ($1.77$M parameters). It is initialized from a principal component analysis (PCA) of the interpolated PSF model below and trained with the same loss as our operator. SeidelConv is fit to the same ten captures with the code of~\cite{saragadam2026broadband}. We also report two PSF models. The first is a $3\times4$ grid of PSFs fit to eight captures, with bilinear interpolation between them. The second is a $19\times24$ grid of $61\times61$ PSFs at a spacing of $28$\,px, initialized from the first training stage of our operator. NAFNet is trained on the ten captures for $1000$ epochs with the loss of Eq.~\eqref{eq:supp_loss} and the same weights as in the simulated tasks.}

\add{Every operator uses the same PnP-HQS solver with a DRUNet denoiser~\cite{zhang2021plug}. It runs $200$ iterations with $10$ CG iterations per data update. The denoiser noise level decreases log-uniformly from $0.05$ to $10^{-4}$, and the data weight is $\lambda=10^{-5}$. The solver starts from the measurement, which is weighted by the response of the operator to a uniform scene, normalized to a maximum of one. SeidelConv is also run with its own released PnP-HQS solver~\cite{saragadam2026broadband}, which uses the same settings.}

\begin{figure*}[t]
\centering
\includegraphics[width=\textwidth]{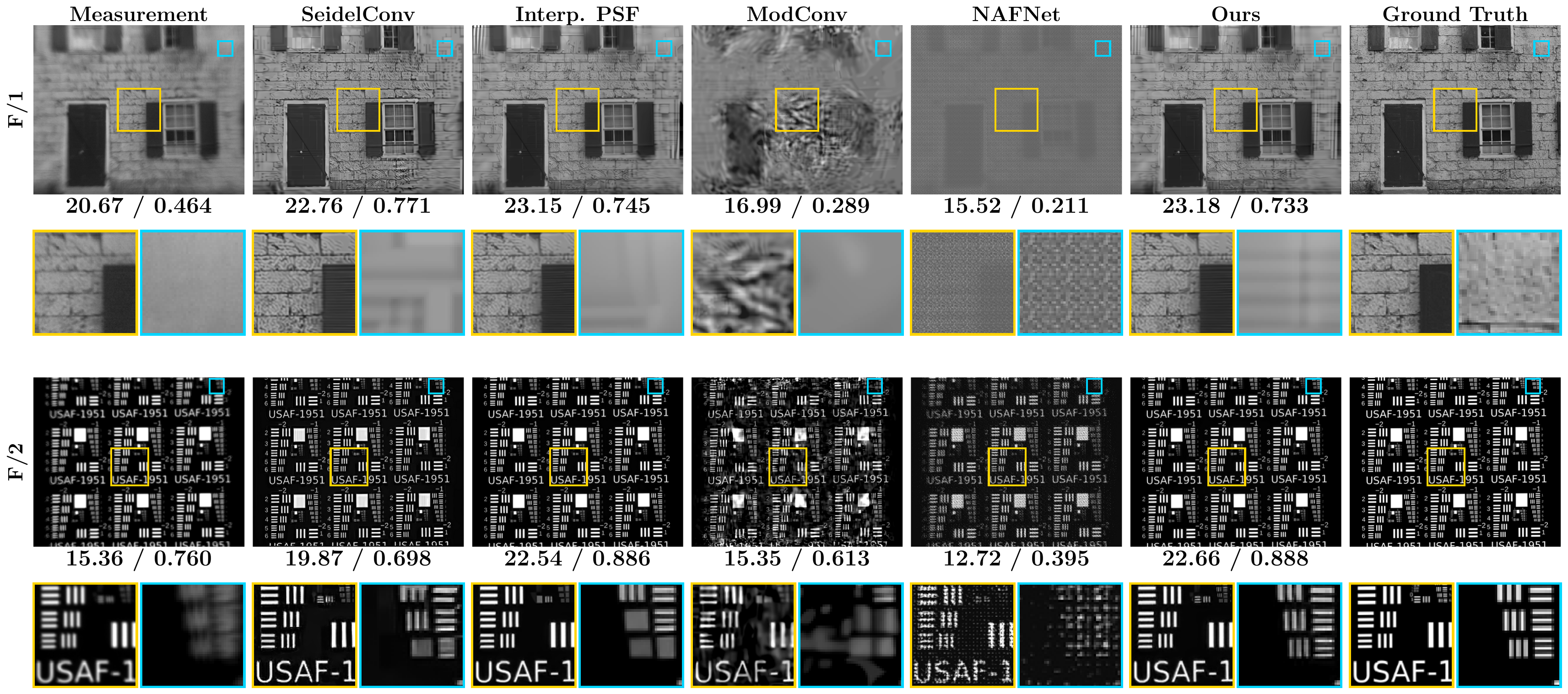}
\caption{\add{Real-lens reconstructions on the F/1 and F/2 objectives, including the interpolated PSF model. SeidelConv is shown with our PnP-HQS solver. Full-image PSNR/SSIM are given below each frame.}}
\label{fig:supp_real}
\end{figure*}

\add{The reference is the displayed test image registered to the sensor grid with the homography provided with the data~\cite{saragadam2026broadband}. We use its green channel and its display values without gamma correction. Every method is scored with the same procedure. Since the provided homography is off by about two pixels on F/2, each reconstruction is first aligned to the reference by a sub-pixel shift estimated with phase correlation. A least-squares gain and offset are then fitted. PSNR and SSIM are computed over the full $512\times640$ sensor, with SSIM at half resolution. Table~\ref{tab:supp_real_regions} also reports the central region and the four $128\times128$ corners. Figure~\ref{fig:supp_real} shows the reconstructions of all methods on both lenses.}

\begin{table*}[t]
\centering
\caption{\add{Real-lens results by region (PSNR (dB) / SSIM). The corners are $128\times128$ pixels. All operators use the same PnP-HQS solver, except the first SeidelConv row, which uses its own solver. The interpolated PSF model is initialized from the first training stage of our operator. Best in bold.}}
\label{tab:supp_real_regions}
\resizebox{\textwidth}{!}{%
\add{%
\begin{tabular}{lcccccc}
\toprule
Method & Full & Center & Top left & Top right & Bottom left & Bottom right \\
\midrule
\multicolumn{7}{l}{\textit{F/1 objective (natural image)}} \\
Measurement                    & 20.67 / 0.464 & 24.54 / 0.670 & 21.32 / 0.324 & 19.46 / 0.190 & 20.87 / 0.469 & 20.37 / 0.266 \\
PSF grid ($3\times4$)          & 19.33 / 0.528 & 15.64 / 0.329 & 20.93 / 0.460 & 19.72 / 0.326 & 21.85 / 0.600 & 21.36 / 0.440 \\
Interpolated PSF ($19\times24$) & 23.15 / 0.745 & 27.07 / 0.778 & 23.90 / 0.560 & 21.34 / 0.372 & 24.26 / 0.682 & \textbf{23.50} / 0.527 \\
SeidelConv~\cite{saragadam2026broadband} & 22.21 / \textbf{0.773} & 26.23 / \textbf{0.795} & 24.47 / 0.604 & 20.92 / 0.394 & 25.80 / 0.737 & 23.06 / 0.534 \\
SeidelConv~\cite{saragadam2026broadband} + PnP-HQS & 22.76 / 0.771 & 26.00 / 0.767 & \textbf{24.73} / \textbf{0.630} & \textbf{21.71} / \textbf{0.413} & \textbf{26.00} / \textbf{0.740} & 23.36 / \textbf{0.557} \\
ModConv                        & 16.99 / 0.289 & 14.59 / 0.278 & 17.90 / 0.299 & 18.93 / 0.215 & 17.66 / 0.419 & 18.55 / 0.288 \\
NAFNet                         & 15.52 / 0.211 & 15.70 / 0.205 & 15.54 / 0.143 & 16.20 / 0.116 & 14.39 / 0.229 & 16.92 / 0.144 \\
Ours                           & \textbf{23.18} / 0.733 & \textbf{27.13} / 0.781 & 23.73 / 0.540 & 21.04 / 0.355 & 23.76 / 0.664 & 22.95 / 0.505 \\
\midrule
\multicolumn{7}{l}{\textit{F/2 objective (resolution chart)}} \\
Measurement                    & 15.36 / 0.760 & 16.51 / 0.681 & 13.51 / 0.523 & 15.21 / 0.607 & 13.20 / 0.476 & 15.19 / 0.583 \\
PSF grid ($3\times4$)          & 19.65 / 0.843 & 19.51 / 0.552 & 19.31 / 0.701 & 21.10 / 0.704 & 19.06 / 0.735 & 17.44 / 0.715 \\
Interpolated PSF ($19\times24$) & 22.54 / 0.886 & 22.14 / 0.624 & \textbf{22.20} / \textbf{0.858} & \textbf{23.63} / \textbf{0.839} & 20.79 / \textbf{0.829} & 21.49 / 0.821 \\
SeidelConv~\cite{saragadam2026broadband} & 20.03 / 0.692 & 20.22 / 0.588 & 20.19 / 0.507 & 22.31 / 0.499 & 19.71 / 0.692 & 18.68 / 0.540 \\
SeidelConv~\cite{saragadam2026broadband} + PnP-HQS & 19.87 / 0.698 & 20.17 / 0.580 & 19.88 / 0.496 & 22.05 / 0.489 & 19.65 / 0.680 & 18.63 / 0.536 \\
ModConv                        & 15.35 / 0.613 & 15.65 / 0.492 & 15.41 / 0.477 & 17.22 / 0.531 & 14.70 / 0.491 & 14.74 / 0.466 \\
NAFNet                         & 12.72 / 0.395 & 13.15 / 0.319 & 11.41 / 0.106 & 12.94 / 0.169 & 10.27 / 0.171 & 11.97 / 0.168 \\
Ours                           & \textbf{22.66} / \textbf{0.888} & \textbf{22.48} / \textbf{0.632} & 22.01 / 0.843 & 23.61 / 0.821 & \textbf{21.03} / 0.818 & \textbf{21.67} / \textbf{0.829} \\
\bottomrule
\end{tabular}}}
\end{table*}

\section{Additional Ablation Studies}
\label{sec:supp_ablation}

We provide the full PSF specifications for the controlled systems used in the ablation and report additional analyses of the learned operator, including whether it recovers the true PSF and how closely its output matches the true operator on natural images. The three shift-invariant systems use an isotropic Gaussian PSF of kernel size $63 \times 63$ with
standard deviation $\sigma \in \{1.5, 3, 7\}$ applied uniformly at every pixel. The spatially-varying system uses an anisotropic Gaussian PSF of kernel size $63 \times 63$ with $\sigma_x = 11$ and $\sigma_y = 5$, whose orientation varies smoothly with pixel position and covers the full range
$[-\pi, \pi]$ from the image center outward.

\begin{figure}[ht]
    \centering
    \subfloat[\scriptsize {Shift-invariant ($\sigma = 3$)}.\label{fig:psf_invariant}]{%
        \includegraphics[width=0.4\linewidth]{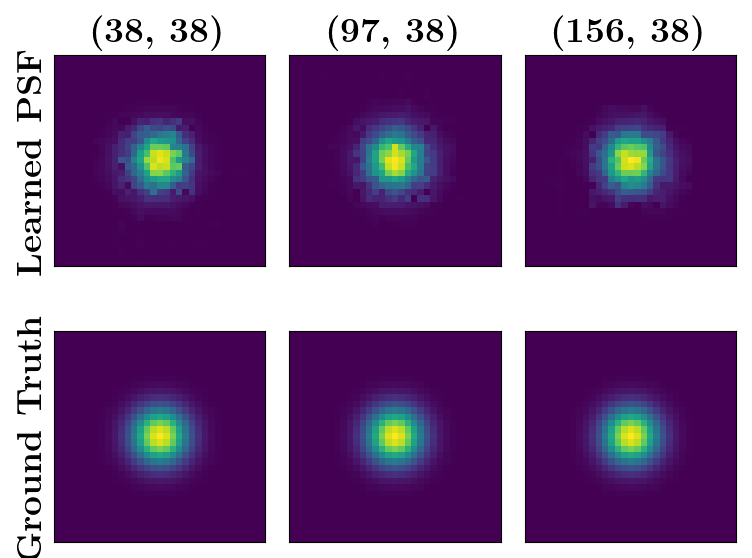}}
    \subfloat[\scriptsize{Spatially-varying.}\label{fig:psf_varying}]{%
        \includegraphics[width=0.4\linewidth]{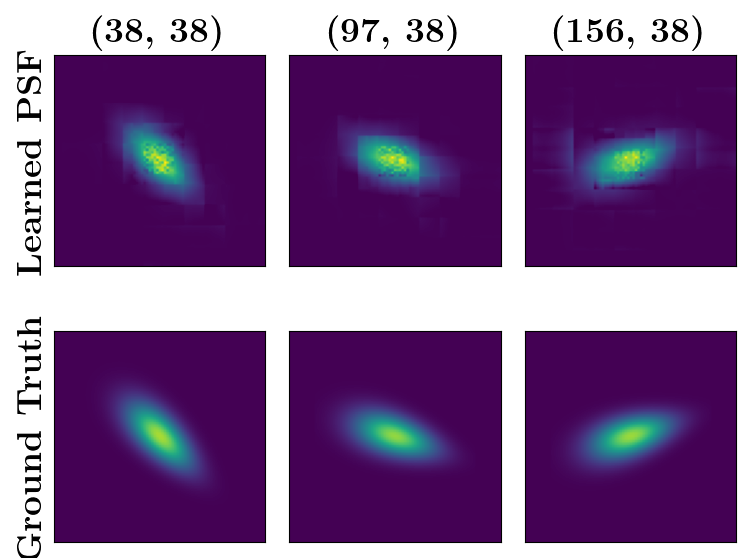}}
    \caption{\textbf{Learned versus true PSF at three locations $(x, y)$.}
    The learned PSF (top row) is nearly identical everywhere for the
    shift-invariant system and rotates with position to track the true
    PSF (bottom row) for the spatially-varying system.}
    \label{fig:psf_gt_vs_learned}
\end{figure}

\paragraph{Spatial structure of the learned $\mathcal{H}$-matrix}
Figure~\ref{fig:psf_gt_vs_learned} compares the learned and true PSF at several image locations. For the shift-invariant system, the learned PSF has the same shape at every location and matches the true PSF in width and profile. For the spatially-varying system, the learned PSF rotates with position to follow the true PSF. This structure emerges from training, since the PSF is never used as a target.

\begin{figure}[ht]
\centering
\includegraphics[width=0.7\columnwidth]{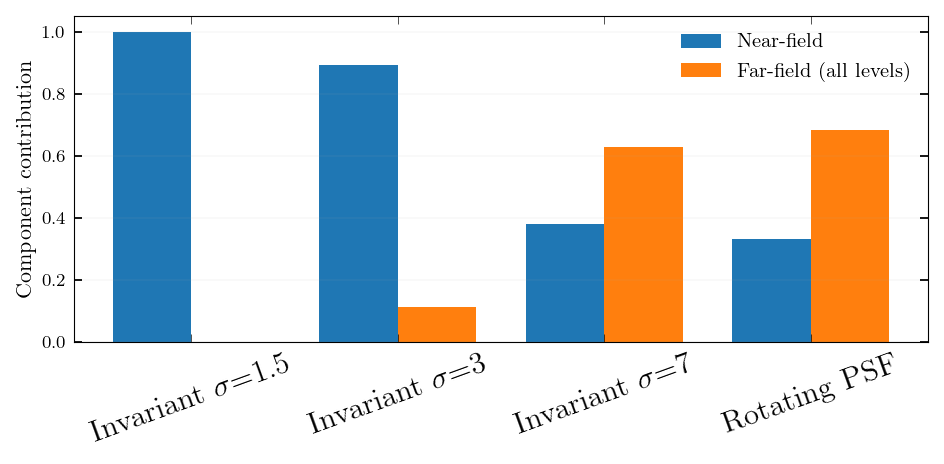}
\caption{\textbf{Near-field versus far-field share.}
Aggregated contribution $\rho_c$ of the near-field block and the
far-field levels across the four imaging systems. The near-field
carries the full operator for narrow PSFs and yields share to the
far-field as the size of the true PSF grows.}
\label{fig:near_vs_far}
\end{figure}

\paragraph{Near-field to far-field interaction}
Figure~\ref{fig:near_vs_far} groups the per-level contributions into the near-field block and the far-field levels. The near-field carries the full operator at $\sigma=1.5$. It drops to about one third for the spatially-varying system as the far-field takes over. The partition shifts toward the far-field as the true PSF grows.

\begin{figure}[b]
\vspace{-1em}
\centering
\includegraphics[width=0.7\linewidth]{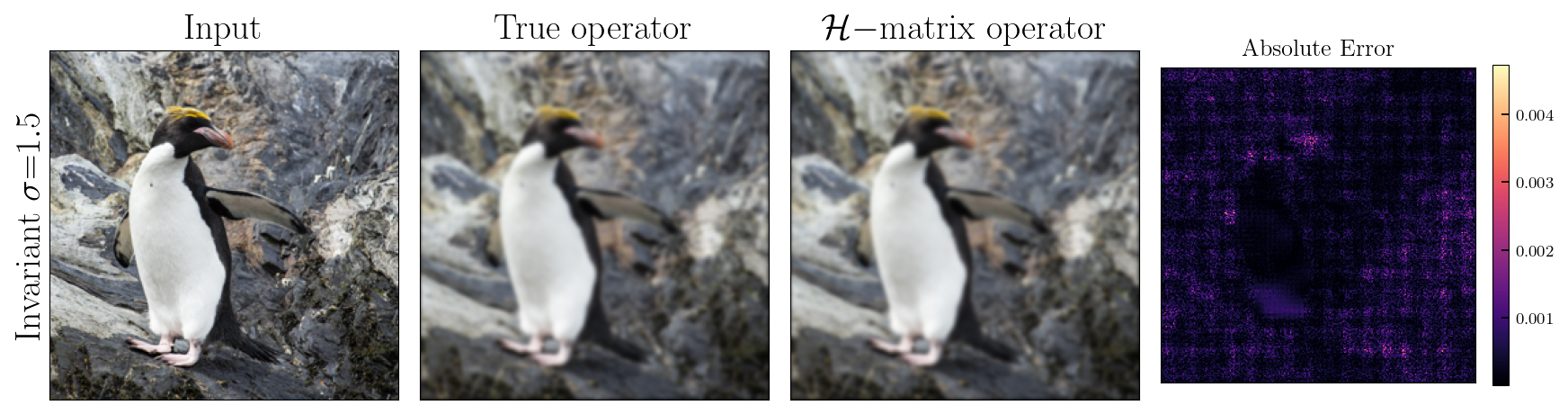}
\\[2pt]
\includegraphics[width=0.7\linewidth]{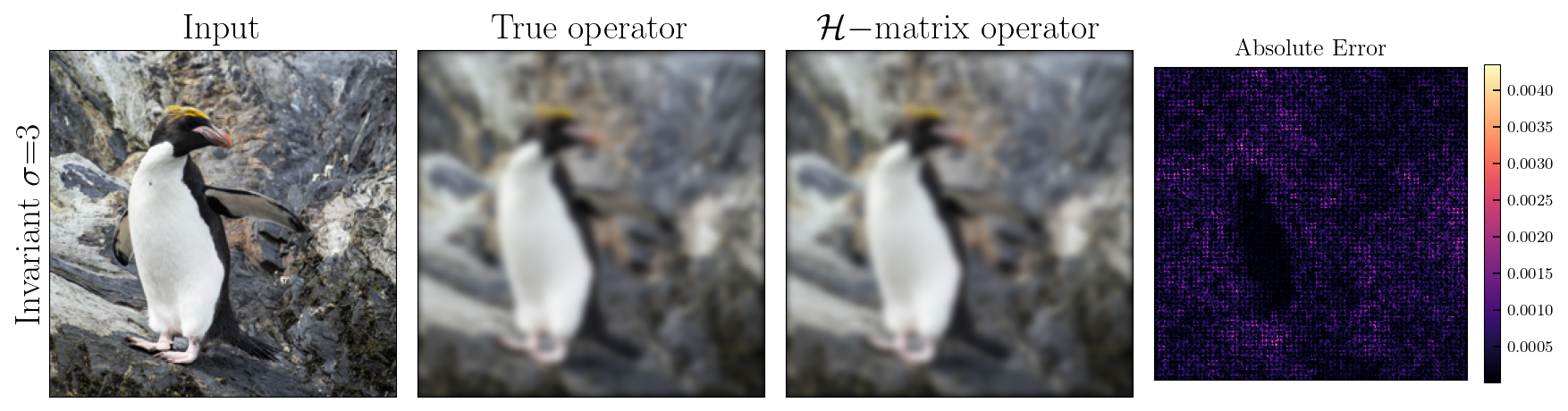}
\\[2pt]
\includegraphics[width=0.7\linewidth]{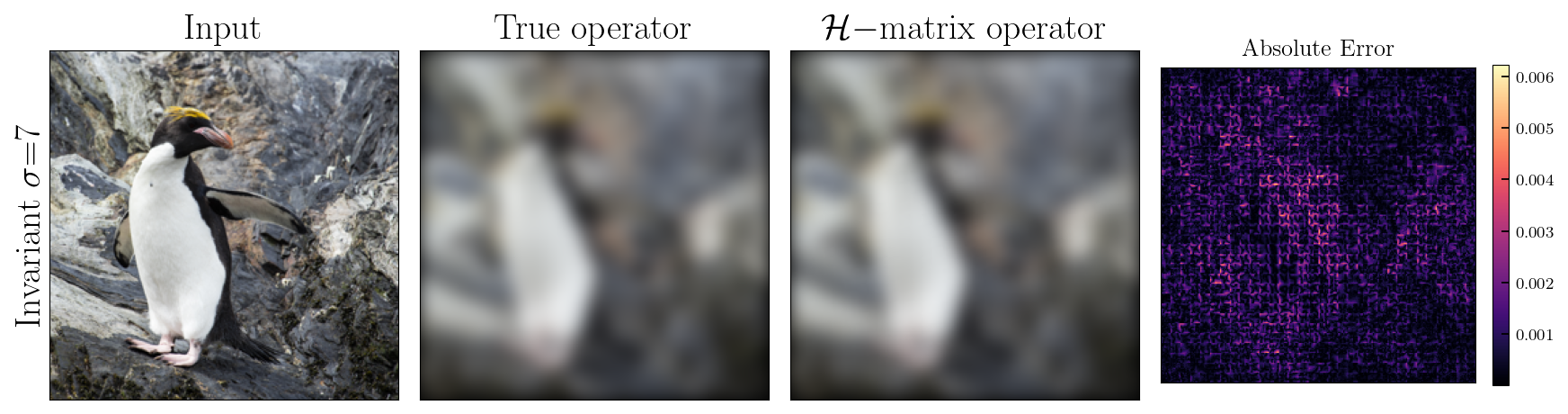}
\\[2pt]
\includegraphics[width=0.7\linewidth]{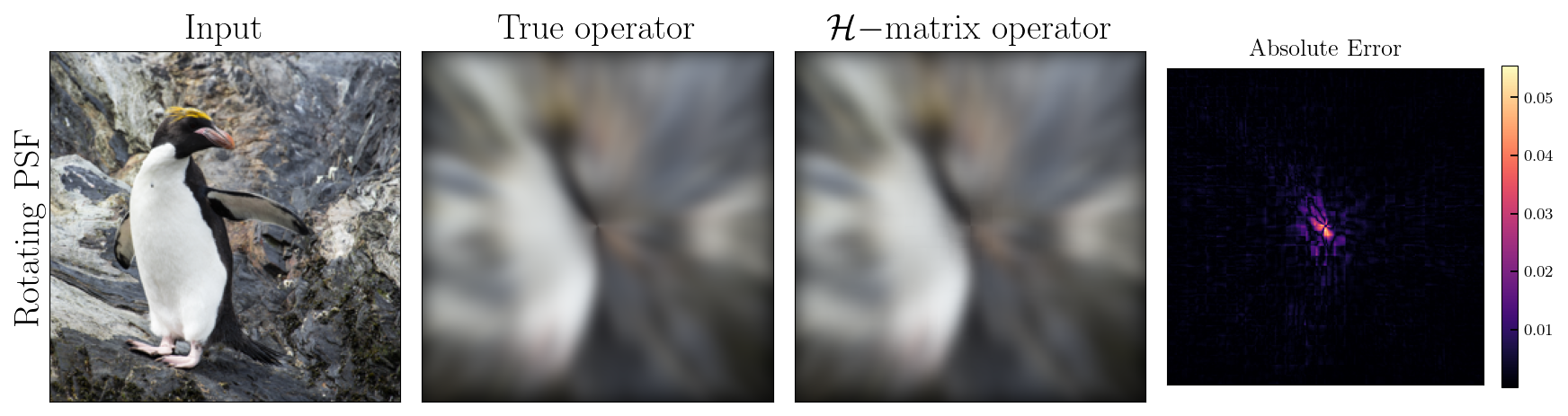}
\caption{\textbf{Operator output against ground truth.}
For each imaging system: input image $\mathbf{x}$, ground-truth output
$\mathbf{A}\mathbf{x}$, learned operator output $\mathcal{H}\mathbf{x}$,
and absolute residual $|\mathcal{H}\mathbf{x} - \mathbf{A}\mathbf{x}|$.
Rows from top to bottom: shift-invariant $\sigma = 1.5$, shift-invariant
$\sigma = 3$, shift-invariant $\sigma = 7$, spatially-varying.}
\label{fig:residual_supp}
\vspace{-1em}
\end{figure}

\paragraph{Operator fidelity}
\label{sec:supp_residual}
We compare the output of the learned $\mathcal{H}$-matrix operator with the true operator on a natural image. Figure~\ref{fig:residual_supp} shows the input $\mathbf{x}$, the true output, the learned output $\mathcal{H}\mathbf{x}$, and the absolute residual
$|\mathcal{H}\mathbf{x} - \mathbf{A}\mathbf{x}|$ for each system. The learned output closely matches the true output, with per-pixel error below $0.01$ for the shift-invariant systems and below $0.05$ for the spatially-varying system.

\end{document}